\documentclass[11pt,letterpaper]{article}
\usepackage[margin=1in]{geometry}
\usepackage{amsmath,amssymb,amsthm,enumitem,microtype,needspace}
\usepackage{tikz}
\usetikzlibrary{arrows.meta}
\usepackage[hidelinks]{hyperref}
\usepackage{palatino}
\definecolor{ink}{HTML}{202632}
\definecolor{bluept}{HTML}{175692}
\definecolor{redpt}{HTML}{C23230}
\definecolor{grayline}{HTML}{69727D}
\definecolor{accent}{HTML}{006C65}
\theoremstyle{remark}
\newtheorem*{remark}{Remark}
\theoremstyle{plain}

\usepackage{hyperref}
\hypersetup{
    colorlinks=true,
    linkcolor=red,
    filecolor=magenta,
    citecolor = blue,
    urlcolor=cyan,
    linktocpage,
}

\tikzset{
  red point/.style={circle,draw=redpt,fill=redpt,inner sep=0pt,minimum size=4.6pt},
  blue point/.style={rectangle,draw=bluept,fill=bluept,inner sep=0pt,minimum size=4.5pt},
  edge line/.style={ink,line width=.9pt,line cap=round,line join=round},
  guide/.style={grayline,densely dashed,line width=.6pt}}
\newtheorem{theorem}{Theorem}[section]
\newtheorem{lemma}[theorem]{Lemma}
\newtheorem{claim}[theorem]{Claim}
\newtheorem{corollary}[theorem]{Corollary}
\newtheorem{proposition}[theorem]{Proposition}

\theoremstyle{definition}
\newtheorem{example}[theorem]{Example}
\newcommand{\OPT}{\mathrm{OPT}}
\newcommand{\gap}{\alpha}
\newcommand{\eps}{\varepsilon}
\newcommand{\base}{L_0}
\newcommand{\co}{\operatorname{cone}^{\circ}}
\newcommand{\doi}[1]{\href{https://doi.org/#1}{\texttt{doi:#1}}}
\newcommand{\classP}{\mathsf{P}}
\newcommand{\classNP}{\mathsf{NP}}
\newcommand{\wgt}{\operatorname{wt}}
\setlist[itemize,1]{label=$\bullet$}
\setlist{itemsep=3pt,topsep=5pt,leftmargin=1.6em}
\hypersetup{pdftitle={Minimum-Weight Planar Bichromatic Spanning Trees},
 pdfauthor={Sujoy Bhore and Joseph S. B. Mitchell},
 pdfsubject={Approximation algorithms and hardness in computational geometry}}

\title{Minimum-Weight Planar Bichromatic Spanning Trees}
\author{Sujoy Bhore\thanks{Department of Computer Science and Engineering,
Indian Institute of Technology Bombay, Mumbai, India.
\texttt{sujoy@cse.iitb.ac.in}}
\and Joseph S.~B. Mitchell\thanks{Department of Applied Mathematics and Statistics,
Stony Brook University, Stony Brook, NY, USA.
\texttt{joseph.mitchell@stonybrook.edu}}}
\date{December 24, 2026}

\begin{document}
\makeatletter
\begingroup
\renewcommand{\@fnsymbol}[1]{\ensuremath{\ifcase#1\or *\or\dagger\else\ddagger\fi}}
\date{}
\maketitle
\endgroup
\makeatother

\begin{abstract}
Let $P$ be a set of $n$ red and blue points in general position in the
plane. A \emph{planar bichromatic spanning tree} of $P$ is a straight-line
spanning tree in which every edge joins points of different colors and
no two edges cross (intersect). Our goal is to compute such a tree of minimum total edge length.

Let $W(P)$ be the minimum weight of a bichromatic spanning tree when
crossings are allowed. We give a deterministic $O(n^2)$-time algorithm
that constructs a planar bichromatic spanning tree of weight at most
$(3+2\sqrt2)W(P)$. 
This significantly improves the $O(\log n)$-approximation of Akitaya et al. (TALG 2025) and establishes that the ratio between the weights of a minimum planar bichromatic spanning tree and a minimum bichromatic spanning tree is bounded by a constant.
On the hardness side, we show that, for every fixed
$\gamma>0$, obtaining the approximation within a factor of $1+n^{-\gamma}$ is NP-hard, even for equally many red and blue points with polynomially bounded integer
coordinates.

If the smaller color class has $k$ points, we give an
$n^{O(\sqrt{k})}$-time exact algorithm, improving the $n^{O(k^5)}$
bound of Borgelt et al.\ (J. Discrete Algorithms, 2009). Our algorithm also finds a maximum-profit planar forest
when the allowed edges have a small vertex cover. We use this extension
to obtain a polynomial-time approximation scheme under a local matching
bound and a condition on completing forests with short edges. Furthermore, we give another scheme for hierarchies of separated mixed clusters.
\end{abstract}

\section{Introduction}\label{sec:intro}

Let $P=R\cup B$ be a set of $n$ points in the plane, where $R$ and $B$
are disjoint nonempty sets of \emph{red} and \emph{blue} points, respectively. We
assume that no three points are collinear and write
$k=\min\{|R|,|B|\}$. An edge $pq$ is the straight-line segment joining
$p$ and $q$, and its length is $|pq|$. It is \emph{bichromatic} if its
endpoints have different colors. A geometric graph $G$ is \emph{bichromatic}
if all its edges are bichromatic, and \emph{planar} if any two edges are
disjoint or meet at a common endpoint. Its \emph{weight} is
$\wgt(G)=\sum_{pq\in E(G)}|pq|$. Our goal is to compute a minimum-weight planar
bichromatic spanning tree of $P$.

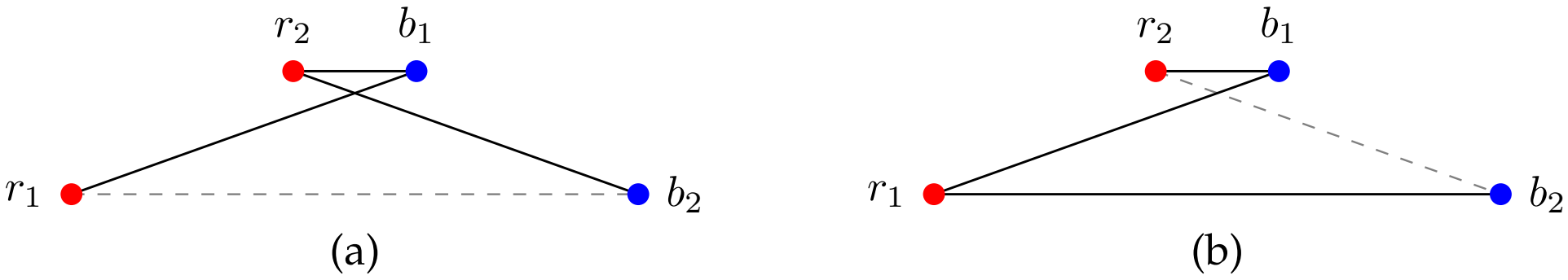
\begin{figure}[htbp]
\centering
\begin{tikzpicture}[
  font=\small, line width=.55pt,
  point/.style={circle,inner sep=0pt,minimum size=4.5pt},
  red disk/.style={point,draw=red,fill=red},
  blue disk/.style={point,draw=blue,fill=blue},
  omitted/.style={gray,dashed,line width=.45pt}]
\foreach \i/\panel in {0/a,1/b}{
  \begin{scope}[xshift=\i*7cm]
    \coordinate (r1) at (0,0);
    \coordinate (r2) at (1.8,1);
    \coordinate (b1) at (2.8,1);
    \coordinate (b2) at (4.6,0);

    \ifnum\i=0
      \draw[omitted] (r1)--(b2);
      \draw (r2)--(b2);
    \else
      \draw[omitted] (r2)--(b2);
      \draw (r1)--(b2);
    \fi
    \draw (r2)--(b1)--(r1);

    \node[red disk,label=left:$r_1$] at (r1) {};
    \node[red disk,label=above:$r_2$] at (r2) {};
    \node[blue disk,label=above:$b_1$] at (b1) {};
    \node[blue disk,label=right:$b_2$] at (b2) {};

    \node at (2.3,-.48) {(\panel)};
  \end{scope}
}
\end{tikzpicture}
\caption{(a) The minimum-weight bichromatic spanning tree
contains both diagonals. (b) Replacing the diagonal $r_2b_2$
with the longer edge $r_1b_2$ yields a minimum-weight planar
bichromatic spanning tree. The omitted edge is dashed in
each panel.}
\label{fig:example}
\end{figure}

A Euclidean minimum spanning tree is by definition always planar. On the other hand, if the planarity constraint is lifted, then it is possible to eliminate all the non-bichromatic edges and compute a minimum spanning tree on the bipartite graph by using standard minimum spanning tree algorithm. However, both of these fail when we consider the tree to be bichromatic as well as planar. 
In Figure~\ref{fig:example}, the four
bichromatic edges form a cycle. Since $2t<s<2$, a minimum-weight
bichromatic spanning tree omits the longer base and contains both
diagonals. A planar tree must omit a diagonal. Replacing the two
diagonals by the other bichromatic pairing duplicates the shorter base
and disconnects the graph.

Let $W(P)$ be the minimum weight of a bichromatic spanning tree and
$\OPT(P)$ for the minimum weight of a planar bichromatic spanning tree.
Thus $W(P)\le\OPT(P)$. We can compute $W(P)$ in $O(n\log n)$
time by finding a minimum spanning tree (MST) of the complete bipartite
geometric graph on $R$ and $B$~\cite{biniaz}.

\paragraph{Previous work.} Every minimum-weight bichromatic perfect matching in the plane is planar~\cite{matching}. Indeed, exchanging the blue endpoints of two
crossing edges would shorten the matching. In the bipartite traveling
salesman problem~\cite{baltz,networks}, the same exchange can split an
alternating tour into two cycles. Similarly, in the case of spanning trees, it can destroy connectivity, as Figure~\ref{fig:example} illustrates.

Grantson, Meijer, and Rappaport~\cite{grantson} asked how much the
planarity constraint can increase the minimum weight of a bichromatic
spanning tree. They considered the worst-case ratio
$\rho_n=\sup_{|P|=n}\frac{\OPT(P)}{W(P)}$
and proved that $3/2\le\rho_n\le n$ for $n\ge4$. For $n=4$, the
lower bound follows by letting $t$ tend to zero in
Figure~\ref{fig:example}.
Borgelt et al.~\cite{borgelt} proved that computing a minimum-weight
planar bichromatic spanning tree is NP-hard. They gave exact algorithms
running in $O(n^3)$ time for points in convex position and in
$n^{O(k^5)}$ time when the smaller color class has size $k$.
For arbitrary point sets, they gave an $O(\sqrt n)$-approximation.
As observed by Akitaya et al.~\cite{akitaya}, the same analysis yields
$\rho_n=O(\sqrt n)$. 
Borgelt et al.~\cite[Section~6]{borgelt} raised two open questions.
\emph{Does the problem admit a constant-factor approximation?}
\emph{Can one design a faster exact algorithm for fixed $k$?}

A related objective is to minimize the length of the longest edge.
This objective has also been studied for bichromatic full Steiner
trees~\cite{steiner}. For planar bichromatic spanning trees,
Abu-Affash et al.~\cite{bottleneck} proved that the bottleneck problem
is NP-hard and gave an $8\sqrt2$-approximation. If the optimum
bottleneck is $\lambda$, this guarantee alone gives an upper bound of
$8\sqrt2(n-1)\lambda$ on the total weight, even when a single edge
accounts for almost all of $W(P)$.

For the minimum-weight problem, Akitaya et al.~\cite{akitaya}
constructed a planar bichromatic spanning tree of weight at most
$O(\log n)\,W(P)$ by combining trees bottom up in a shifted quadtree.
Since the bound is relative to $W(P)$, it gives both an
$O(\log n)$-approximation and $\rho_n=O(\log n)$. They asked whether
a constant-factor approximation exists, whether $\rho_n$ is bounded
by a constant, and whether the problem is APX-hard.

\subsection{Our Contributions.}

In Section~\ref{sec:algorithm}, we give a deterministic
$O(n^2)$-time algorithm that constructs a planar bichromatic
spanning tree $T$ satisfying
\begin{equation}\label{eq:intro}
 W(P)\le\OPT(P)\le\wgt(T)\le(3+2\sqrt2)W(P).
\end{equation}
Thus, we obtain a $(3+2\sqrt2)$-approximation and establish that
$\rho_n\le 3+2\sqrt2$, resolving two open questions of
Akitaya et al.~\cite{akitaya} and Borgelt et al.~\cite{borgelt}.

Our algorithm builds a spanning tree by successively merging
components of a forest. The main idea is to maintain a feasible
labeling of the points, in the spirit of the Hungarian
method~\cite{kuhn}. Each point $p$ receives a real label $a(p)$
such that $a(p)+a(q)\le |pq|$ for every bichromatic edge $pq$.
We call an edge \emph{tight} if the equality holds.A key geometric observation is that no two \emph{tight}
edges, i.e., edges $pq$ satisfying $a(p)+a(q)=|pq|$,
can cross. At each step,
we select a component and adjust the labels of its red and blue
points in opposite directions until an outgoing edge becomes
tight, while preserving the tightness of all previously added
edges. This ensures planarity throughout the construction.

However, the main difficulty is to control the total weight of the
resulting tree. To this end, we introduce a rule for selecting
components based on their formation times and the lengths of their
shortest outgoing edges. This rule allows us to bound the total
weight by a weighted sum of these lengths over the nodes of the
binary merge tree. The two children of each internal node receive
coefficients $2+\sqrt2$ and $1+\sqrt2$, respectively. For each
$x\ge0$, we exploit the \emph{laminar structure} of the merge tree to
compare this sum with the number of connected components of the
graph induced by bichromatic edges of length at most $x$.
Now, by integrating over all $x$ and using Kruskal's characterization
of the minimum spanning tree weight yields the desired factor
of $3+2\sqrt2$.

The NP-hardness result of Borgelt et al.~\cite{borgelt} leaves open
whether the problem admits an FPTAS. In Section~\ref{sec:hard}, we
rule out such a scheme by establishing a stronger inapproximability bound.
In Section~\ref{sec:hard} we show that, for every fixed $\gamma>0$,
there is no polynomial-time $(1+n^{-\gamma})$-approximation unless
$\classP=\classNP$. This excludes a fully polynomial-time approximation
scheme (FPTAS). Our reduction encodes a planar satisfiability instance
by chains of red-blue pairs. Up to an arbitrarily small additive error,
$\OPT(P)-W(P)$ equals $\sqrt2-1$ times the minimum number of unsatisfied
clauses. The point sets of the reduction admit a polynomial-time
approximation scheme (PTAS), as we show in Appendix~\ref{sec:scheme}.

In Section~\ref{sec:exact} we significantly improve the $n^{O(k^5)}$ bound of Borgelt
et al.~\cite{borgelt} to $n^{O(\sqrt{k})}$. In particular,
we obtain an $n^{O(\sqrt n)}$-time exact algorithm for arbitrary point
sets. The smaller color class covers every bichromatic edge. We use
this fact to bound the branchwidth of a triangulation containing an
optimal tree. More generally, for any set of allowed edges with a vertex
cover of size $q$, we can compute a maximum-profit planar forest in
$n^{O(\sqrt{q+1})}$ time. Edge weights may be positive or negative, and the number of
edges in the forest can be specified as part of the input.

In Section~\ref{sec:short} we use the forest algorithm to maximize the
savings from short edges within grid cells. This gives a PTAS under a
local matching bound and a condition on completing planar forests.
We show why a bound on the bottleneck of an optimal tree alone does
not suffice for this argument. In Section~\ref{sec:clusters} we give a
different PTAS for hierarchies of separated mixed clusters by averaging
over levels of the hierarchy. 

\section{A Constant-Factor Approximation Algorithm}\label{sec:algorithm}

A natural approach to computing a planar bichromatic spanning
tree is to adapt Kruskal's algorithm. Consider the bichromatic
edges in nondecreasing order of their lengths and add an edge
if it neither creates a cycle nor crosses any previously added
edge. However, as observed by Borgelt et al.~\cite{borgelt},
this approach may result in a disconnected forest.

In this section, we present a constant-factor approximation
algorithm for the minimum-weight planar bichromatic spanning
tree problem. In fact, we prove the following stronger result.

\begin{theorem}\label{thm:main}
Let $P$ be a set of $n$ red and blue points in general position
in the plane. One can deterministically compute in $O(n^2)$ time
and space a planar bichromatic spanning tree of $P$ of weight
at most $3+2\sqrt{2}$ times the weight of a minimum-weight
bichromatic spanning tree of $P$.
\end{theorem}

Our algorithm begins with a forest consisting of $n$ isolated
points and successively joins pairs of trees until a single
tree remains. At each step, we first select a tree in the
current forest and then determine an edge connecting it to
another tree. The choice of the edge ensures planarity, whereas
the order in which the trees are selected plays a crucial role
in bounding the weight of the resulting spanning tree.

We first describe how to join two trees while maintaining
planarity. We then specify the order in which the trees are
joined and analyze the weight of the resulting tree.


\subsection{Joining Two Trees}\label{sec:joining}

Let $G$ be the complete bipartite geometric graph on the color classes.
Following the labeling convention of the Hungarian
method~\cite{kuhn}, we assign a real-valued label $a(p)$
to each point $p\in P$. A labeling is \emph{feasible} if
$a(p)+a(q)\le |pq|$ for every bichromatic edge $pq$.
A labeling is \emph{feasible}
when $a(p)+a(q)\le |pq|$ for each $pq\in E(G)$. The \emph{slack} is
$s(pq)=|pq|-a(p)-a(q)$, and an edge of zero slack is \emph{tight}.
The following simple observation is the key to maintaining
planarity throughout the algorithm.

\begin{lemma}\label{lem:planar}
No two tight edges of a feasible labeling cross.
\end{lemma}
\begin{proof}
Suppose, for the sake of contradiction, that two tight edges
$r_1b_1$ and $r_2b_2$ cross, where $r_i$ is red and $b_i$ is
blue, for $i=1,2$. By the strict triangle inequality at the
crossing point, we have
\[
 |r_1b_2|+|r_2b_1|<|r_1b_1|+|r_2b_2|
 =\sum_{i=1}^2\big(a(r_i)+a(b_i)\big)
 \le |r_1b_2|+|r_2b_1|,
\]
where the equality follows from tightness and the last
inequality follows from feasibility, a contradiction.
\end{proof}

By Lemma~\ref{lem:planar}, to ensure planarity, it suffices to
maintain a feasible labeling under which every edge of the
current forest $F$ is tight. We next describe how to join two
trees of $F$ while preserving this property.

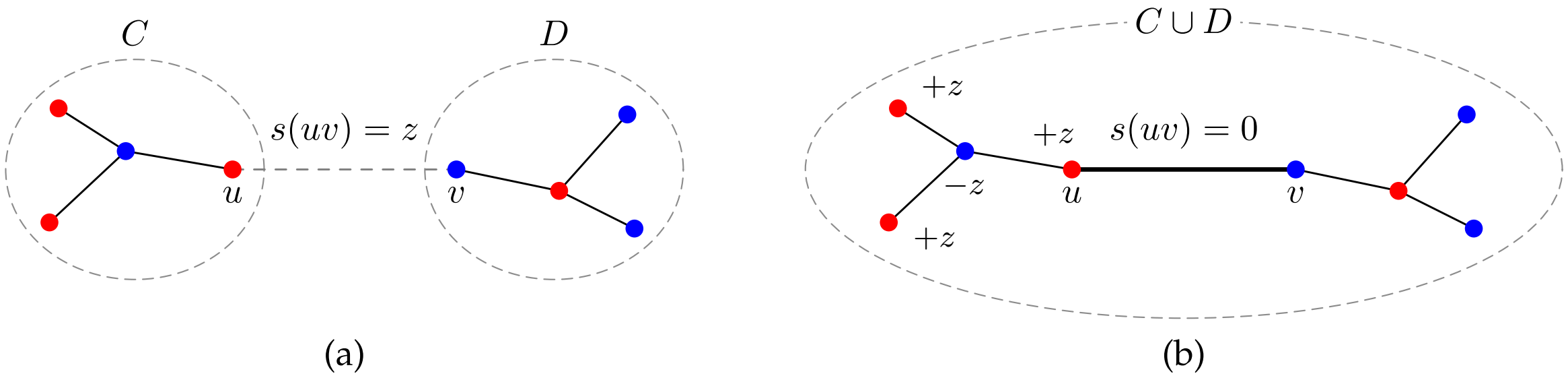
\begin{figure}[htbp]
\centering
\begin{tikzpicture}[
  font=\small,
  line width=.55pt,
  line cap=round,
  line join=round,
  pt/.style={circle,inner sep=0pt,minimum size=5pt,fill=#1},
  boundary/.style={draw=black!45,thin,densely dashed},
  change/.style={font=\footnotesize,inner sep=1pt}]

\foreach \i in {0,1}{
  \begin{scope}[xshift=\i*8.25cm]

    \coordinate (a) at (.37,.60);
    \coordinate (b) at (.28,-.52);
    \coordinate (p) at (1.03,.18);
    \coordinate (u) at (2.08,0);
    \coordinate (v) at (4.28,0);
    \coordinate (q) at (5.29,-.21);
    \coordinate (c) at (5.96,.54);
    \coordinate (d) at (6.03,-.58);

    \ifnum\i=0
      \draw[boundary] (1.12,0) ellipse (1.27cm and 1.08cm);
      \draw[boundary] (5.24,0) ellipse (1.27cm and 1.08cm);

      \node at (1.12,1.34) {$C$};
      \node at (5.24,1.34) {$D$};

      \draw[gray,dashed] (u)--(v);
      \node at (3.18,.38) {$s(uv)=z$};

    \else
      \draw[boundary] (3.18,0) ellipse (3.72cm and 1.46cm);
      \node[fill=white,inner sep=2pt]
        at (3.18,1.46) {$C\cup D$};

      \draw[line width=1.25pt] (u)--(v);
      \node at (3.18,.38) {$s(uv)=0$};

      \node[change] at (.81,.81) {$+z$};
      \node[change] at (.73,-.68) {$+z$};
      \node[change] at (1.02,-.16) {$-z$};
      \node[change] at (1.90,.34) {$+z$};
    \fi

    \draw (a)--(p)--(b) (p)--(u)
          (c)--(q)--(d) (q)--(v);

    \foreach \x in {a,b,u,q}
      \node[pt=red] at (\x) {};
    \foreach \x in {p,v,c,d}
      \node[pt=blue] at (\x) {};

    \node[below=1pt] at (u) {$u$};
    \node[below=1pt] at (v) {$v$};

    \node at (3.18,-1.83)
      {\ifnum\i=0 (a)\else (b)\fi};

  \end{scope}
}
\end{tikzpicture}
\caption{Joining two trees. (a) An edge $uv$ of minimum slack
$z$ leaving $C$. (b) Updating the labels in $C$ makes $uv$
tight while preserving the tightness of the edges in both trees.}
\label{fig:label-update}
\end{figure}

We identify each connected component of $F$ with its point set.
For a component $C$, let $\delta(C)$ denote the set of edges
of $G$ with exactly one endpoint in $C$. Assume that $F$ has
at least two components. Select a component $C$ and let $uv$
be an edge of minimum slack in $\delta(C)$, where $u\in C$
and $v\in D$ for some other component $D$
(see Figure~\ref{fig:label-update}(a)).

Our goal is to make $uv$ tight while keeping all edges of $F$
tight. To this end, let $z=s(uv)$. We increase by $z$ the
labels of all points in $C$ having the same color as $u$ and
decrease by $z$ the labels of all points in $C$ having the
opposite color. The labels of the points outside $C$ remain
unchanged. We then add $uv$ to $F$, as illustrated in
Figure~\ref{fig:label-update}(b).

The edge $uv$ is now tight by construction. The following
lemma shows that the labeling remains feasible and that all
previously added edges remain tight.

\begin{lemma}\label{lem:join}
The new labeling is feasible, all edges of the resulting
forest are tight, and the trees on $C$ and $D$, together
with $uv$, form a planar bichromatic tree.
\end{lemma}

\begin{proof}
The slack of every edge with both endpoints in $C$ remains
unchanged, since the label of one endpoint increases by $z$
and that of the other decreases by $z$. Clearly, the slack of
every edge with both endpoints outside $C$ also remains unchanged.

For each edge in $\delta(C)$, its slack either increases or
decreases by $z$. Since $uv$ is an edge of minimum slack in
$\delta(C)$, the new slack of every such edge is nonnegative.
Thus, the new labeling is feasible. Moreover, $uv$ becomes
tight, while all the edges of $F$ remain tight. Since $uv$
joins two distinct components, the result follows from
Lemma~\ref{lem:planar}.
\end{proof}

By Lemma~\ref{lem:join}, we can start with $n$ isolated points,
each with label zero, and repeat the above operation $n-1$
times to obtain a planar bichromatic spanning tree. This holds
regardless of the order in which the components are selected.
However, the choice of this order is crucial for obtaining a
good approximation ratio, as we describe next.




\subsection{Choosing the Order of Component Merges}\label{sec:order}

For every proper nonempty $C\subset P$ let
$\ell(C)=\min_{pq\in\delta(C)}|pq|$. Assign a formation time $t(C)$ to
each component, initially zero. Set $\beta=1/\sqrt2$ and define
\[
 H(C)=
 \begin{cases}
   \beta\ell(C) & |C|=1,\\
   t(C)+\ell(C) & |C|\ge2.
 \end{cases}
\]
Start with isolated points and zero labels. Until one tree remains,
perform the following steps, resolving ties by fixed orders.\nopagebreak
\begin{enumerate}
\item Select a component $C$ minimizing $H(C)$ and put $h=H(C)$.
\item Choose a minimum-slack edge $uv$ leaving $C$, with $u\in C$ and
$v\in D$. Change the labels in $C$ as in Section~\ref{sec:joining}.
\item Add $uv$ and set $t(C\cup D)=h$.
\end{enumerate}
Only the chosen edge enters the forest. A step with $z=0$ still merges
two components. The successive times are nondecreasing since $H$ is
unchanged for the other components and $H(C\cup D)>h$ if the union is
proper. By Lemma~\ref{lem:join} we obtain a planar bichromatic spanning
tree after $n-1$ steps.

To illustrate the algorithm, consider the point set in
Figure~\ref{fig:example}. Suppose that the first two components
selected by the algorithm are $\{r_2\}$ and $\{r_1\}$, in this
order. The algorithm adds the edges $r_2b_1$ and $r_1b_1$,
setting $a(r_2)=2t$ and $a(r_1)=s$, respectively. The slacks
of the two edges $r_2b_2$ and $r_1b_2$ incident to the remaining
isolated point $b_2$ are $s-2t$ and $2-s$, respectively.
Since $s>1+t$, we have $2-s<s-2t$. Thus, the algorithm adds
the longer of the two edges, $r_1b_2$, and obtains the planar
bichromatic spanning tree shown in Figure~\ref{fig:example}(b).

\subsection{Bounding the Labels}\label{sec:labels}

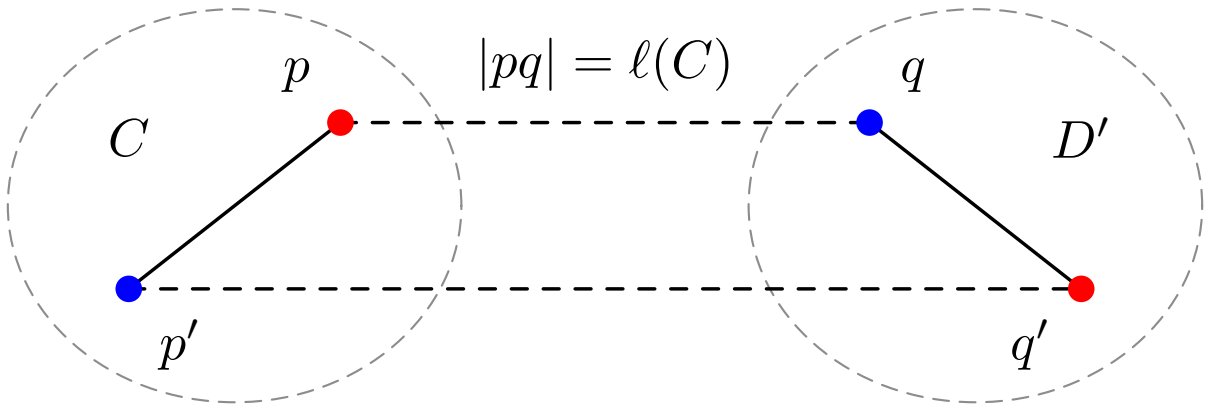
\begin{figure}[htbp]
\centering
\begin{tikzpicture}[
  font=\small, line cap=round,
  pt/.style={circle,fill=#1,inner sep=0pt,minimum size=5pt},
  boundary/.style={black!45,thin,densely dashed},
  tight/.style={line width=.65pt},
  cut/.style={line width=.65pt,dashed}]

  \coordinate (p)  at (-1.75, .55);
  \coordinate (q)  at ( 1.75, .55);
  \coordinate (pp) at (-3.15,-.55);
  \coordinate (qq) at ( 3.15,-.55);

  \draw[boundary] (-2.45,0) ellipse (1.50cm and 1.30cm);
  \draw[boundary] ( 2.45,0) ellipse (1.50cm and 1.30cm);
  \node at (-3.15,.45) {$C$};
  \node at ( 3.15,.45) {$D'$};

  \draw[tight] (pp)--(p) (q)--(qq);

  \draw[cut] (p)--(q)
    node[midway,above=2pt] {$|pq|=\ell(C)$};
  \draw[cut] (pp)--(qq);

  \node[pt=red, label=above left:$p$]    at (p)  {};
  \node[pt=blue,label=above right:$q$]   at (q)  {};
  \node[pt=blue,label=below right:$p'$]  at (pp) {};
  \node[pt=red, label=below left:$q'$]   at (qq) {};

\end{tikzpicture}
\caption{The solid edges $pp'$ and $qq'$ are tight, and the
dashed edges $pq$ and $p'q'$ leave $C$. The component $D'$
containing $q$ need not be the component $D$ joined to $C$.}
\label{fig:shift}
\end{figure}

\begin{lemma}\label{lem:slack}
If the selected component $C$ has at least two points, then $z\le\ell(C)$.
\end{lemma}
\begin{proof}
Choose a shortest edge $pq$ in $\delta(C)$ with $p\in C$. If $q$ were
isolated, $H(\{q\})\le\beta|pq|<|pq|\le H(C)$, a contradiction. Take
incident forest edges $pp'$ and $qq'$ as in Figure~\ref{fig:shift}.
Both are tight, and $p'q'$ is bichromatic and leaves $C$. Thus
\[
 s(pq)+s(p'q')=|pq|+|p'q'|-|pp'|-|qq'|\le2|pq|.
\]
The smaller slack is at most $|pq|$.
\end{proof}

Put $c=1+1/\beta=1+\sqrt2$. Labels remain fixed between the formation
of a component and its next merge.

\begin{lemma}\label{lem:labels}
At formation every $p\in C$ satisfies $-t(C)\le a(p)\le c\,t(C)$.
If a singleton is selected at time $h$, then $z\le ch$.
\end{lemma}
\begin{proof}
Induct on the steps. The assertion is immediate initially. At a merge
the unchanged labels of $D$ already belong to $[-h,ch]$. If $|C|\ge2$,
Lemma~\ref{lem:slack} gives $z\le h-t(C)$, so the new labels are in
the same interval. If $C=\{p\}$ then $a(p)=0$. A closest point $q$ of
the other color satisfies $a(q)\ge-h$ by induction. Hence
$0\le z\le s(pq)\le\ell(C)+h=h/\beta+h=ch$.
\end{proof}

\subsection{Bounding the Weight}\label{sec:weightalg}

Form the binary merge tree $\mathcal M$, distinguishing the selected
child $C$ from the other child $D$. For a nonroot node $X$ with parent
$\pi(X)$ define $L(X)=t(\pi(X))-t(X)$ and put $\omega(X)=c+1$ for a
selected child and $\omega(X)=c$ otherwise. Since the merge time is at
most $H(X)$,
\begin{equation}\label{eq:time}
 0\le L(X)\le
 \begin{cases}
   \beta\ell(X) & |X|=1,\\
   \ell(X) & |X|\ge2.
 \end{cases}
\end{equation}

\begin{lemma}\label{lem:charge}
For $h_*=t(P)$, $\displaystyle\wgt(T)\le
\sum_{X\ne P}\omega(X)\ell(X)-2ch_*$.
\end{lemma}
\begin{proof}
Immediately before a merge the new edge has length
$|uv|=a(u)+a(v)+z\le c\,t(C)+c\,t(D)+z$.
Each nonroot node occurs once as a child, each internal node twice as a
parent, and leaves have time zero. Thus
$\sum_{X\ne P}L(X)=\sum_{X\ne P}t(X)+2h_*$. Write $z_X=z$ for the
selected child and $z_X=0$ for its sibling. Then
\begin{equation}\label{eq:sumtime}
 \wgt(T)\le\sum_{X\ne P}\big(cL(X)+z_X\big)-2ch_*.
\end{equation}
For the nonselected child use~\eqref{eq:time}. For a selected
nonsingleton use also Lemma~\ref{lem:slack}. For a selected singleton,
$h=L(X)=\beta\ell(X)$ and Lemma~\ref{lem:labels} gives
$cL(X)+z_X\le2c\beta\ell(X)=(c+1)\ell(X)$.
\end{proof}

Let $E_x$ consist of all bichromatic edges of length at most $x$, put $G_x=(P,E_x)$, and
let $\kappa(x)$ count the components of $G_x$, including isolated vertices.

\begin{lemma}\label{lem:count}
For $x\ge0$, $\displaystyle\sum_{X\ne P\,:\,\ell(X)>x}\omega(X)
\le(2c+1)(\kappa(x)-1)$.
\end{lemma}
\begin{proof}
We mark the nonroot nodes $X$ with $\ell(X)>x$. They are unions of
components of $G_x$. There are none for $\kappa(x)=1$. Otherwise, form the
laminar family of marked sets, $P$, and the components of $G_x$,
removing duplicates. Its inclusion tree has $\kappa(x)$ leaves. Each
internal node has at least two children partitioning it, and belongs to
$\mathcal M$. Give each marked node its value $\omega(X)$ and the
others zero.

For $j\ge3$ children the sum of their values is at most
$j(c+1)\le(2c+1)(j-1)$ since $c(j-2)-1\ge0$. For two children the
bound is immediate unless both are marked. In that case they are
disjoint descendants in $\mathcal M$ covering the parent. Each lies in
one of its two original child subtrees, so they must be the two original
children. Exactly one was selected and the sum is $2c+1$. Summing over
internal nodes proves the claim since the sum of $j-1$ is $\kappa(x)-1$.
\end{proof}

\begin{lemma}\label{lem:weight}
The constructed tree satisfies $\wgt(T)\le(3+2\sqrt2)W(P)-2ch_*$.
\end{lemma}
\begin{proof}
After Kruskal's algorithm~\cite{kruskal} has processed all edges of
$G$ of length at most $x$, its forest has $\kappa(x)$ components. Integrating
the number of longer edges in the final MST gives
$W(P)=\int_0^\infty(\kappa(x)-1)\,dx$. Integrate Lemma~\ref{lem:count}
and apply Lemma~\ref{lem:charge}, using $2c+1=3+2\sqrt2$.
\end{proof}

\begin{remark}[A simpler priority rule]
By setting $\beta=1$, we obtain a simpler algorithm with a
slightly weaker approximation guarantee. In this case,
$H(C)=t(C)+\ell(C)$ for every component $C$.
Lemma~\ref{lem:slack} continues to hold since $t(C)>0$
for every nonsingleton component $C$.

Since $c=2$, the coefficients in~\eqref{eq:sumtime} are at
most $4$ and $2$ for selected and nonselected children,
respectively. Thus, for $j=2$, their sum is at most $6$,
whereas for $j\ge3$, it is at most $4j\le6(j-1)$.
Consequently, the same analysis yields a $6$-approximation.
\end{remark}


\subsection{Running Time}\label{sec:running}

We maintain two matrices $L$ and $S$ indexed by the components
of the current forest. For each ordered pair of distinct
components $C,D$, let
\[
 L(C,D)=\min_{\substack{r\in C\cap R\\ b\in D\cap B}}|rb|
 \qquad\text{and}\qquad
 S(C,D)=\min_{\substack{r\in C\cap R\\ b\in D\cap B}}s(rb).
\]
We store an edge attaining each minimum, with the convention
that the minimum over an empty set is $+\infty$. Both matrices
can be initialized in $O(n^2)$ time and space.

In each iteration, we select a component $C$ of minimum
priority and find an edge $uv$ of minimum slack leaving $C$
by scanning the corresponding row and column of $S$.
If $u\in C$ is red, we subtract $z=s(uv)$ from row $C$
and add $z$ to column $C$ of $S$. If $u$ is blue, we reverse
the signs. In either case, the edges attaining the minima
remain unchanged.

Upon joining $C$ and $D$, we replace their respective rows
and columns in both matrices by their entrywise minima.
Since $\ell(X)$ remains unchanged for every other component
$X$, only the priority of the new component needs to be
computed. Thus, each iteration takes $O(n)$ time. As there
are $n-1$ iterations, the algorithm runs in $O(n^2)$ time
and uses $O(n^2)$ space.



\medskip
The following corollary is an immediate consequence of
Theorem~\ref{thm:main}.

\begin{corollary}\label{cor:rho}
There is a deterministic $(3+2\sqrt{2})$-approximation algorithm
for the minimum-weight planar bichromatic spanning tree problem.
Moreover, $\rho_n\le 3+2\sqrt{2}$ for all $n\ge 2$.
\end{corollary}

\begin{remark}[Rational coordinates]\label{sec:bits}
For points with rational coordinates, the same approximation
guarantee can be achieved in polynomial bit complexity.
By scaling, we may assume that all coordinates are integers
of absolute value at most $D$, where $D\ge 1$. Let $\xi$ be
the largest power of two at most $1/(10^4nD^3)$, and round
each distance up to the nearest multiple of $\xi$.

The rounded distances satisfy the triangle inequality.
Moreover, the strict inequality in Lemma~\ref{lem:planar}
is preserved. Indeed, suppose that $uv$ and $xy$ cross at
$o$, where $|uo|\ge |uv|/2$ and $ux$ is bichromatic.
Since $\triangle uvx$ has area at least $1/2$,
$\triangle uox$ has area at least $1/4$. By Heron's formula,
$|uo|+|ox|-|ux|\ge 1/(729D^3)>2\xi$.

Applying Lemma~\ref{lem:weight} to the rounded distances
and observing that $h_*\ge\beta$, we obtain
\[
 \wgt(T)\le (2c+1)\big(W(P)+(n-1)\xi\big)-2c\beta
 \le (2c+1)W(P).
\]
Finally, all labels and slacks are multiples of $\xi$, and
all priorities are of the form $\xi(I+J/\sqrt{2})$, where
$I$ and $J$ are integers of polynomial bit length. Thus,
all arithmetic operations and comparisons can be performed
in polynomial time.
\end{remark}

\begin{figure}[htbp]
\centering
\begin{tikzpicture}[
  font=\small, line cap=round, line join=round,
  pt/.style={circle,fill=#1,inner sep=0pt,minimum size=5pt},
  tree/.style={black,line width=.65pt},
  omitted/.style={gray,dashed,line width=.55pt}]

\foreach \i in {0,1}{
  \begin{scope}[xshift=\i*6.6cm]
    \coordinate (A) at (0,0);
    \coordinate (B) at (1.75,2);
    \coordinate (C) at (2.25,2);
    \coordinate (D) at (4,0);

    \draw[tree] (B)--(C)--(D);
    \ifnum\i=0
      \draw[tree] (A)--(B);
      \draw[omitted] (A)--(D);
    \else
      \draw[omitted] (A)--(B);
      \draw[tree] (A)--(D);
    \fi

    \path (A)--node[above left] {$s$} (B)
             --node[above=2pt] {$\delta$} (C)
             --node[above right] {$s$} (D)
             --node[above] {$1$} (A);

    \foreach \p in {A,C} \node[pt=blue] at (\p) {};
    \foreach \p in {B,D} \node[pt=red]  at (\p) {};

    \node at (2,-.48)
      {\ifnum\i=0 (a) $\delta+2s$\else (b) $\delta+1+s$\fi};
  \end{scope}
}
\end{tikzpicture}
\caption{(a) An optimal bichromatic spanning tree.
(b) A minimum-weight bichromatic spanning tree whose edges are
tight under a single feasible labeling. The omitted edge is dashed.}
\label{fig:tight}
\end{figure}
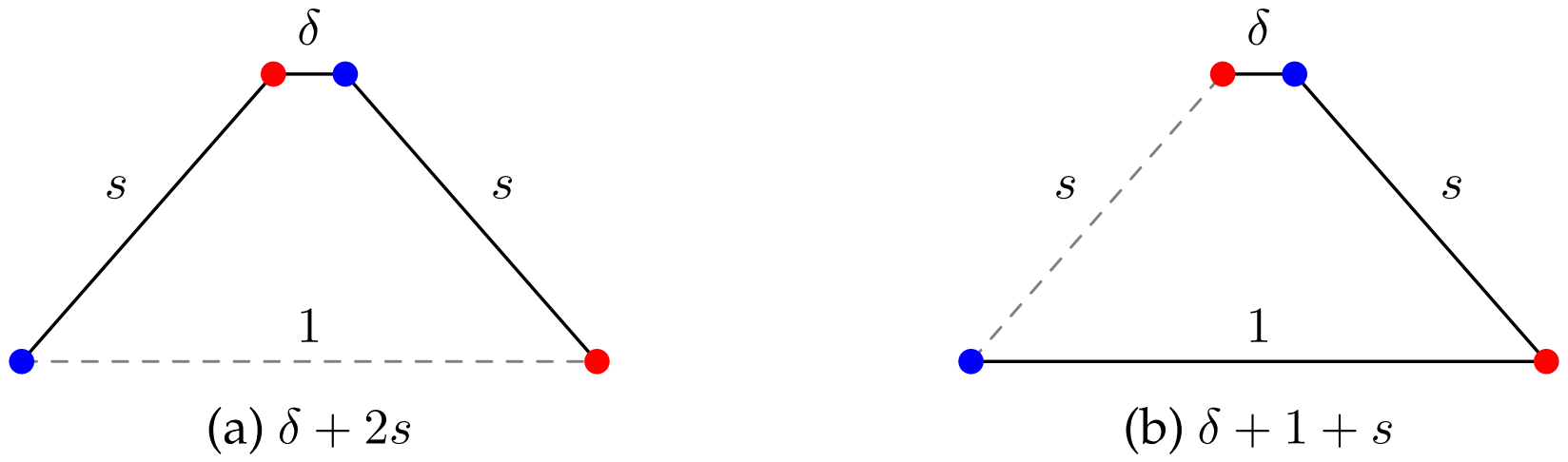

\begin{remark}[Limitation of the labeling method]
Consider the alternately colored isosceles trapezoid in
Figure~\ref{fig:tight}, with bases of lengths $\delta$ and $1$
and height $\sqrt{2\delta}$, where $0<\delta<1/4$. Its leg
length $s$ satisfies $(1+\delta)/2<s<1$, and hence
$W(P)=\OPT(P)=\delta+2s$.

Under any feasible labeling, the sum of the four labels is at
most $1+\delta<2s$. Thus, both legs cannot be tight, and every
spanning tree of tight edges must contain both bases. The
resulting approximation ratio $(1+\delta+s)/(\delta+2s)$
approaches $3/2$ as $\delta\to0$.
\end{remark}

\section{Hardness of Approximation}\label{sec:hard}

Borgelt et al.~\cite{borgelt} proved that computing a
minimum-weight planar bichromatic spanning tree is NP-hard.
In this section, we strengthen their result by establishing
a lower bound on the approximation ratio achievable in
polynomial time. In particular, our result rules out a fully
polynomial-time approximation scheme (FPTAS) unless
$\classP=\classNP$. More precisely, we prove the following.

\begin{theorem}\label{thm:hard}
For every fixed $\gamma>0$, the minimum-weight planar bichromatic spanning
tree problem admits no polynomial-time $(1+n^{-\gamma})$-approximation
unless $\classP=\classNP$. This holds for $n/2$ red and $n/2$ blue points
in general position with polynomially bounded integer coordinates.
\end{theorem}

We reduce from \emph{Sided Var-Linked Planar Monotone 3SAT}~\cite{brunner}.
A formula $\Phi$
has variables $x_1,\ldots,x_p$ and clauses $C_1,\ldots,C_m$, $m\ge1$.
Each clause contains one, two or three literals, all of the same sign.
The given rectilinear drawing represents the variables by disjoint
horizontal segments along a common line in order. The positive and negative
clauses are horizontal segments above and below the line, respectively.
The Vertical segments join clauses to their variables. All intersections are
prescribed incidences. Brunner et al.~\cite{brunner}
proved NP-hardness even with this drawing and at most three occurrences
per variable. We use this restriction throughout.

Let $U(\Phi)$ denote the minimum number of unsatisfied clauses and put
$\gap=\sqrt2-1$.

\begin{lemma}\label{lem:reduction}
Given $\Phi$, its drawing and a rational $0<\eta\le10^{-3}$, we can
construct a set $P$ of $n=2M+m$ rational points in general position,
with $M$ independent of $\eta$, such that for $\base=M-1+2m$,
\begin{equation}\label{eq:two}
 |W(P)-\base|\le\eta,\qquad
 \big|\OPT(P)-(\base+\gap U(\Phi))\big|\le\eta.
\end{equation}
More precisely,
\begin{enumerate}[label=\textup{(\roman*)}]
\item\label{item:upper} an assignment leaving $u$ clauses unsatisfied gives a
planar bichromatic spanning tree of weight at most $\base+\gap u+\eta$,
\item\label{item:lower} any planar bichromatic spanning tree $T$ gives an
assignment leaving at most $(\wgt(T)-\base+\eta)/\gap$ clauses unsatisfied.
\end{enumerate}
All constructions take polynomial time, including in the bit length of $\eta$.
\end{lemma}

\subsection{The Construction}\label{sec:grid}

A \emph{site} consists of a red and a blue point very close to a designated
integer grid location. A \emph{chain} is a sequence of sites at consecutive
unit grid distances. We use $M$ sites and one point $q_j$ for each clause
$C_j$. The \emph{grid weight} $\wgt_0(T)$ measures distances between the
original grid locations, giving zero to an intrasite edge. We ensure
\begin{equation}\label{eq:round}
 |\wgt_0(T)-\wgt(T)|<\eta\qquad\text{for every spanning tree $T$.}
\end{equation}
Crossings are always tested on the actual segments.

\begin{figure}[htbp]
\centering
\begin{tikzpicture}[
  font=\small, >=Stealth, line cap=round, line join=round,
  line width=.65pt,
  pt/.style={circle,inner sep=0pt,minimum size=5pt,fill=#1},
  terminal/.style={pt=white,draw=black},
  link/.style={black!55,dashed},
  gap/.style={densely dotted,line width=.9pt},
  callout/.style={->,thin,font=\footnotesize}]

\foreach \i/\x in {1/0,2/4.8,3/9.6}{
  \begin{scope}[xshift=\x cm]
    \draw[->] (0,.55)--(3.4,.55)--(3.4,-.55)--(0,-.55);
    \node at (1.7,0) {$x_{\i}$};
  \end{scope}
}
\draw[link] (3.4,.55)--(4.8,.55) (8.2,.55)--(9.6,.55);

\foreach \x/\d/\h in {1.2/1/2.55,6/1/2,10.8/1/2.55,
                       2.2/-1/2.55,7/-1/2.55}{
  \draw[yscale=\d] (\x,.55) node[pt=black] {}
    --(\x,1)--++(.36,0)--++(0,.45)--++(-.36,0)--(\x,\h);
}
\draw (1.2,2.55)--(5.45,2.55) (10.8,2.55)--(6.55,2.55)
      (2.2,-2.55)--(4.05,-2.55) (7,-2.55)--(5.15,-2.55);

\draw[gap] (5.45,2.55)--(6.55,2.55) (6,2)--(6,2.55)
           (4.05,-2.55)--(5.15,-2.55);
\foreach \x/\y in {5.45/2.55,6/2,6.55/2.55,4.05/-2.55,5.15/-2.55}
  \node[terminal] at (\x,\y) {};
\node[pt=red,label=above:$q_1$]  at (6,2.55) {};
\node[pt=blue,label=below:$q_2$] at (4.6,-2.55) {};

\draw[callout] (2.65,1.225) node[right] {detour} -- (1.63,1.225);
\draw[callout] (8.35,1.82) node[right] {terminal site} -- (6.68,2.47);
\draw[callout] (8.35,-2) node[right] {clause chain} -- (7.07,-2);
\end{tikzpicture}
\caption{Grid construction for $(x_1\lor x_2\lor x_3)\land
(\neg x_1\lor\neg x_2)$. Black disks and open circles mark
attachment and terminal sites, respectively. Dashed segments
represent connecting chains. Dotted segments have grid length
two. Unit subdivisions are omitted.}
\label{fig:layout}
\end{figure}
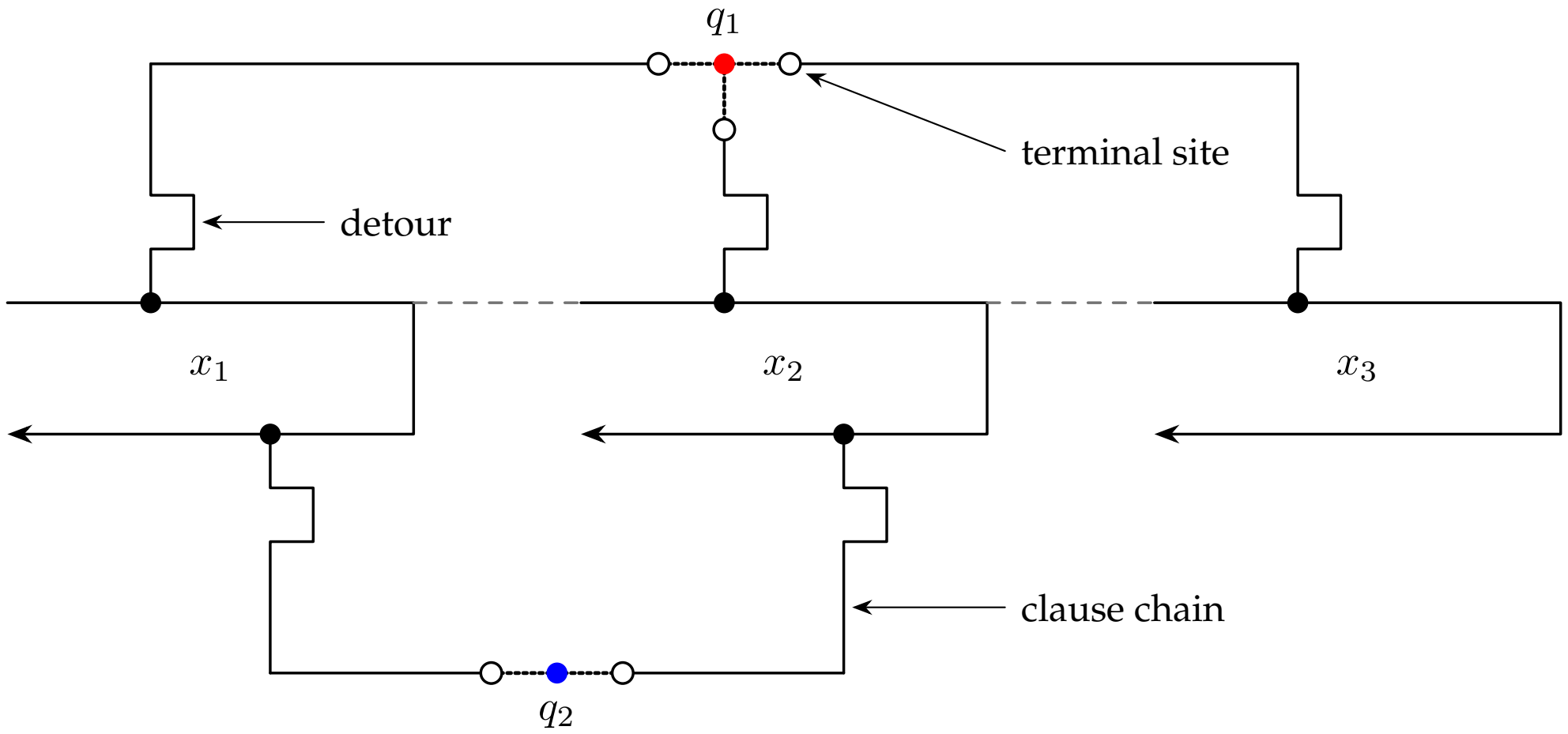

We shorten each clause segment to its extreme incidences, possibly a single
point. Then, we extend variable segments slightly if necessary and separate
coincident incidence columns, moving clause ends with their extreme
incidences. A sufficiently small perturbation keeps disjoint nonincident
segments disjoint. Equivalently, break ties in column order before
assigning coordinates. Replace distinct abscissae and ordinates by ranks,
translate the variable line to $y=0$ and scale by $100$. The resulting
drawing has polynomially bounded integer coordinates. Use a site at every
integer step of the following paths, except as specified at the clauses
(see Figure~\ref{fig:layout}).

\paragraph{Variables and Connecting chains.}
For the interval $[l_i,r_i]$ of $x_i$ traverse
\[
 (l_i,10)\ \longrightarrow\ (r_i,10)\ \longrightarrow\
 (r_i,-10)\ \longrightarrow\ (l_i,-10).
\]
The positive occurrences attach along the upper run of this \emph{variable
chain} and negative ones along the lower run at the corresponding incidence
columns. All positive attachments precede all negative ones. We join $(r_i,10)$
to $(l_{i+1},10)$ by a horizontal \emph{connecting chain} for each $i<p$,
sharing its endpoints with the two variable chains.

\paragraph{Clauses.}
For three literals place $q_j$ at the middle incidence on its clause
segment, for two at the midpoint, and for one at the sole incidence.
For each \emph{clause chain}, follow the incidence from its attachment to
the clause segment and then, if necessary, along that segment toward $q_j$.
Stop two units short, leaving the intermediate location empty. The last
site is a \emph{terminal}. To force a right-angle turn, replace the ten
steps between distances $10$ and $20$ outward from each attachment by
eight steps right, ten outward and eight left. We use the first turn of
this detour below.

\begin{claim}\label{cl:grid}
The graph $H$ on the sites with edges at unit grid distance is a tree.
Its edges are exactly the consecutive pairs on the chains. The only other
locations at distance less than three from $q_j$ are its own terminals,
at distance two.
\end{claim}
\begin{proof}
The variable and connecting chains form a tree. Each clause chain meets
it only at its attachment, and chains of a clause stop before meeting
each other. The variable rows are $20$ units apart. Opposite runs of a
detour with overlapping projections are separated by at least eight units.
Detours stay within eight units of their columns in $20\le |y|\le30$.
The spacing of $100$ separates other columns, levels and nonincident
segments. At a right-angle bend the two neighbors are $\sqrt2$ apart.
Final runs approach $q_j$ from distinct coordinate directions, so their
terminals are at least $2\sqrt2$ apart. The midpoint in a two-literal
clause is at least $50$ units from the bends, and the analogous distance
for three literals is at least $100$. These observations exclude additional
unit distances and prove the assertion about $q_j$.
\end{proof}

\subsection{Joining Consecutive Sites}\label{sec:rules}

Within a chain, denote the two points at each site by $\mathsf{A}$ and $\mathsf{B}$. On a variable
chain, $\mathsf{A}$ is red at even grid parity and blue at odd parity, with $\mathsf{B}$ the
other point. Here parity refers to the sum of the grid coordinates. Use
the same convention on negative clause chains and interchange the names
on positive ones. Thus at an upper attachment the clause's $\mathsf{A}$ is the
variable's $\mathsf{B}$. At a lower attachment the names agree. Internal sites on
connecting chains need only one point of each color.

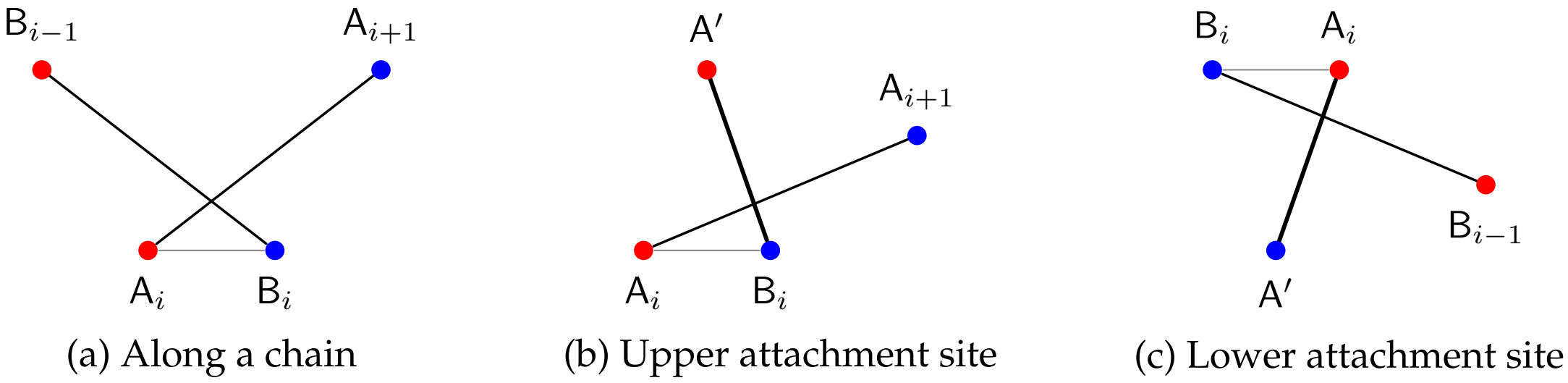
\begin{figure}[htbp]
\centering
\begin{tikzpicture}[
  font=\small, line cap=round, line width=.65pt,
  pt/.style={circle,fill=#1,inner sep=0pt,minimum size=5pt},
  site/.style={black!45,thin},
  clause/.style={line width=1.1pt}]

\begin{scope}
  \node[pt=red, label=below:$\mathsf{A}_i$] (a) at (-.58,0) {};
  \node[pt=blue,label=below:$\mathsf{B}_i$] (b) at ( .58,0) {};
  \draw[site] (a)--(b);
  \draw (b)--(-1.55,1.65) node[pt=red, label=above:$\mathsf{B}_{i-1}$] {};
  \draw (a)--( 1.55,1.65) node[pt=blue,label=above:$\mathsf{A}_{i+1}$] {};
  \node at (0,-.98) {(a) Along a chain};
\end{scope}

\begin{scope}[xshift=5.2cm]
  \node[pt=red, label=below:$\mathsf{A}_i$] (a) at (-1.25,0) {};
  \node[pt=blue,label=below:$\mathsf{B}_i$] (b) at (-.09,0) {};
  \draw[site] (a)--(b);
  \draw (a)--(1.25,1.05) node[pt=blue,label=above:$\mathsf{A}_{i+1}$] {};
  \draw[clause] (b)--(-.67,1.65) node[pt=red,label=above:$\mathsf{A}'$] {};
  \node at (0,-.98) {(b) Upper attachment site};
\end{scope}

\begin{scope}[xshift=10.4cm]
  \node[pt=blue,label=above:$\mathsf{B}_i$] (b) at (-1.25,1.65) {};
  \node[pt=red, label=above:$\mathsf{A}_i$] (a) at (-.09,1.65) {};
  \draw[site] (a)--(b);
  \draw (b)--(1.25,.60) node[pt=red,label=below:$\mathsf{B}_{i-1}$] {};
  \draw[clause] (a)--(-.67,0) node[pt=blue,label=below:$\mathsf{A}'$] {};
  \node at (0,-.98) {(c) Lower attachment site};
\end{scope}
\end{tikzpicture}
\caption{The three forbidden pairs of edges, with $\mathsf{A}_i$
shown in red. In (b) and (c), subscripts refer to the variable
chain. The bold edge leads to $\mathsf{A}'$, the $\mathsf{A}$-point
of the next site on the clause chain. Separations within sites
are exaggerated.}
\label{fig:rules}
\end{figure}

Consecutive sites on a variable or clause chain can be joined by an
\emph{$\mathsf{A}$-edge} or a \emph{$\mathsf{B}$-edge}, joining like names. Since terminals
have the parity of $q_j$ and each clause is monotone, their $\mathsf{A}$ points
have the same color. Give $q_j$ the other color. A terminal edge to $q_j$
is an outgoing $\mathsf{A}$-edge. We enforce three rules, with directions taken in
traversal order.
\begin{enumerate}[label=\textup{(\alph*)},ref=\alph*]
\item\label{rule:chain} At internal sites of variable and clause chains an
incoming $\mathsf{B}$-edge crosses an outgoing $\mathsf{A}$-edge. This holds also at a
terminal with outgoing edge to $q_j$.
\item\label{rule:attach} At an upper attachment the first $\mathsf{A}$-edge of a
clause chain crosses the outgoing variable $\mathsf{A}$-edge. At a lower attachment
it crosses the incoming variable $\mathsf{B}$-edge.
\item\label{rule:connect} At internal sites of a connecting chain the two
consecutive edges do not cross, for any choices on the two sides.
\end{enumerate}
Figure~\ref{fig:rules} shows the forbidden pairs. We call a chain
\emph{unbroken} if every consecutive pair of sites is joined. Choose one
edge per pair on an unbroken variable or clause chain in a planar tree.
The chosen edges form an $\mathsf{A}$-sequence followed by a $\mathsf{B}$-sequence, either
possibly empty. Connecting the terminal of an unbroken clause chain to
$q_j$ forces $\mathsf{A}$-edges throughout that chain.

\begin{lemma}\label{lem:geometry}
In polynomial time one can place all points in general position so that
(\ref{rule:chain})--(\ref{rule:connect}) and~\eqref{eq:round} hold.
For fixed $\eta$, common scaling gives integer coordinates polynomially
bounded in $n$.
\end{lemma}
\begin{proof}
Let $\tau=\eta/(100n)$. At each attachment let $g$ be the unit vector
pointing out along its clause chain, and shift the location by $-\tau g$.
Choose centers for sites and clause points within $\tau/100$ of their
resulting locations, with no three centers collinear.

For a site with center $p$, initially put $\mathsf{A}=p$ and $\mathsf{B}=p+\zeta v$. Use the
variable-chain names and neighbors at shared sites. For preceding and
following centers $p_-,p_+$ let $d_-=p-p_-$ and $d_+=p_+-p$. Use the
center of $q_j$ as $p_+$ at a terminal. Put $v=d_-+d_+$ at internal
variable and clause sites other than attachments, and at terminals.
This includes the upper right variable corner. At attachments let $v=e$
be the horizontal traversal unit vector, $(1,0)$ above and $(-1,0)$
below. At internal connecting sites use $(0,1)$, naming the points
arbitrarily. At the two ends of a variable chain use $(1,0)$. Each
clause point starts at its center.

\paragraph{Crossings at a site.}
Two edges starting at $\mathsf{A},\mathsf{B}$ with displacement vectors $u,w$ cross if
$su-tw=\zeta v$ for $0<s,t<1$. Write $\co(u,-w)$ for the strictly
positive combinations of the two independent vectors. If $v$ is in this
cone at $\zeta=0$, the coefficients stay positive and bounded for
sufficiently small $\zeta$. Multiplication by $\zeta$ gives $s,t$.
For Figure~\ref{fig:rules}(a), the limiting vectors $u,-w$ are $d_+,d_-$.
Noncollinearity of the centers ensures independence even along initially
straight runs.

At an attachment let $d'=p'-p$ point toward the first clause-chain
neighbor. In the orthonormal basis $(e,g)$, the vectors $d_-,d_+,d'$ are
within $\tau/50$ of $e-\tau g,e+\tau g,(1+\tau)g$, respectively. Their
angular order with $e$ is $-d',d_-,e,d_+,d'$. In particular
\[
 e\in\co(d_+,d_-)\cap\co(d_+,-d')\cap\co(d',d_-).
\]
The first inclusion gives~(\ref{rule:chain}). The clause edge starts at
the variable's $\mathsf{B}$ point above and its $\mathsf{A}$ point below, so the other two
give~(\ref{rule:attach}). At a connecting site the vertical line through
its points separates the neighboring sites, giving~(\ref{rule:connect}).

\paragraph{Precision.}
Let $L=\lceil10^5n^2/\tau\rceil$. Choose centers on the lattice of mesh
$1/L$ in squares of half-side $\tau/200$ about the prescribed positions.
Fewer than $n^2$ lines through previously chosen centers are forbidden.
Each contains at most $n^2+1$ points of a square array of $n^2+1$ rows
and columns. Such an array fits, so testing it suffices. Nonzero
determinants of lattice vectors have magnitude at least $L^{-2}$.
Take $\zeta=L^{-6}$. The preliminary coordinates lie in $L^{-7}\mathbb Z$.
Move each point, including the clause points, by at most $L^{-12}$ onto
the lattice of mesh $L^{-14}$, using the same line-avoidance construction
in a square of half-side $L^{-12}/2$. For the final pair let
$\widehat v=(\mathsf{B}-\mathsf{A})/\zeta$ and use the final edge vectors $u,w$. Cramer's
rule gives
\[
 D=\det(u,-w),\qquad
 s=\zeta\frac{\det(\widehat v,-w)}{D},\qquad
 t=\zeta\frac{\det(u,\widehat v)}{D}.
\]
At the centers all three determinants have the same sign and magnitude
at least $L^{-2}$. The limiting edge vectors have norm at most three and
$\|v\|\le5$. Each edge vector changes by at most $11\zeta$ and
$\|\widehat v-v\|\le2L^{-12}/\zeta=2\zeta$. Bilinearity bounds the change
of each determinant by $200\zeta<L^{-2}/2$. Thus $s,t$ are positive and
at most $40\zeta L^2<1$. The separating lines on connecting chains rotate
by $O(\zeta)$ and still separate the neighboring sites.

Each point moves by at most $2\tau$ from its grid location, giving weight
error at most $4(n-1)\tau<\eta$. If $b_\eta$ is the bit length of $\eta$,
the arithmetic after rank compression uses $O(\log n+b_\eta)$ bits per
number. For fixed $\eta$, multiplication by $L^{14}$ gives the required
integer coordinates.
\end{proof}

\subsection{The Weight of a Planar Bichromatic Spanning Tree}\label{sec:weightred}

Consider three consecutive sites $x,y,z$ at the first detour turn of a
clause chain with corner $y$. If the chain uses $\mathsf{B}$-edges up to $y$, keep
$\mathsf{B}_x\mathsf{B}_y$, omit the link from $y$ to $z$, and use $\mathsf{B}_x\mathsf{A}_z$ instead.
Continue with $\mathsf{A}$-edges through the terminal to the clause point. Sites
$x,z$ have equal parity, so the new diagonal is bichromatic. Its grid
length $\sqrt2$ increases the grid weight by $\gap$.

\begin{figure}[htbp]
\centering
\begin{tikzpicture}[
  font=\small, line cap=round, line join=round, line width=.65pt,
  pt/.style={circle,fill=#1,inner sep=0pt,minimum size=5pt},
  site/.style={black!45,thin},
  omitted/.style={gray,dashed,line width=.55pt},
  diagonal/.style={line width=1.1pt}]

\foreach \i in {0,1}{
  \begin{scope}[xshift=\i*6.6cm]

    \coordinate (bx) at (0,0);
    \coordinate (by) at (0,1.8);
    \coordinate (bz) at (1.8,1.8);
    \coordinate (az) at (1.58,1.42);

    \draw (0,-.62)--(bx)--(by);
    \draw[site] (az)--(bz);

    \ifnum\i=0
      \draw (by)--node[above] {$1$} (bz)--(3.35,1.8);
      \node at (1.5,-1.12) {(a) $\mathsf{B}$-edges};
    \else
      \draw[omitted] (by)--(bz);
      \draw[diagonal] (bx)--node[below right]
        {$\sqrt{2}$} (az);
      \draw (az)--(3.35,1.42);

      \node at (1.5,-1.12)
        {(b) Switch to $\mathsf{A}$-edges};
    \fi

    \node[pt=blue,label=left:$\mathsf{B}_x$]
      at (bx) {};
    \node[pt=red,label=above:$\mathsf{B}_y$]
      at (by) {};
    \node[pt=blue,label=above:$\mathsf{B}_z$]
      at (bz) {};
    \node[pt=red,label=below right:$\mathsf{A}_z$]
      at (az) {};

  \end{scope}
}
\end{tikzpicture}
\caption{Joining an unsatisfied clause. In (b), the bold
diagonal replaces the dashed edge, increasing the grid weight
by $\sqrt{2}-1$. After contracting each site to a single
vertex, $y$ is a leaf.}
\label{fig:diagonal}
\end{figure}
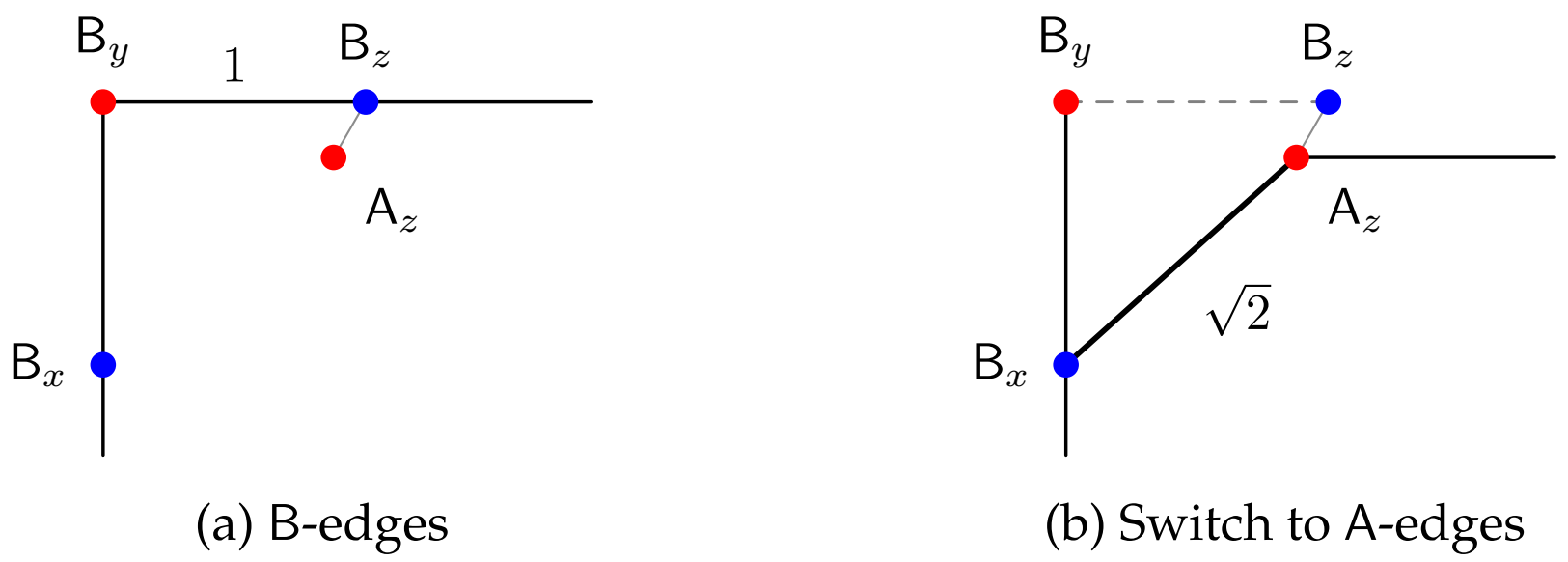
\begin{proof}[Proof of Lemma~\ref{lem:reduction}]
\emph{From an assignment to a tree.}
Include every intrasite edge. For true variables use $\mathsf{B}$-edges
along the variable chain, and for false ones use $\mathsf{A}$-edges. Start each
clause chain at the same point as the two variable edges at its attachment.
The conventions give
\[
\begin{array}{lccc}
  \text{Value of }x_i&\text{Variable chain}&
              \text{Chain for }x_i&\text{Chain for }\neg x_i\\
  \text{True}  &\mathsf{B}&\mathsf{A}&\mathsf{B}\\
  \text{False} &\mathsf{A}&\mathsf{B}&\mathsf{A}
\end{array}
\]
Continue with the same type on each clause chain. At each end of a
connecting chain use the point chosen on the variable chain and the
opposite color at its neighbor. Internal sites allow the two ends to be
chosen independently. Join the remaining consecutive sites by arbitrary
bichromatic edges.

For each satisfied clause choose one true literal and connect the $\mathsf{A}$
point of its terminal to $q_j$. For an unsatisfied clause choose one
chain, apply Figure~\ref{fig:diagonal}(b), and attach $q_j$ in the same
way. Contracting sites initially gives the tree $H$. Replacing $yz$ by
$xz$ preserves connectivity since $xy$ remains. The turns are on
distinct clause chains. Attaching clause leaves and expanding sites
preserves the tree property.

All external edges at a common site use the same point, except at
internal connecting sites where~(\ref{rule:connect}) applies. Intrasite
edges share endpoints with all their incident edges. Edges with no
common location are disjoint on the grid. The intermediate grid
locations on length-two links are unoccupied. Each diagonal is in its own
unit square with interior free of other segments. Any two such disjoint
grid segments, including point segments, are at distance at least
$1/\sqrt2$. Indeed a closest pair can use an endpoint, and a grid point
off a grid line of slope $0,\infty,1,-1$ is at least this far from it.
Collinear gaps are at least one. Displacements of $2\tau$ therefore
preserve disjointness.

The grid weight is $(M-1)+2m+\gap u$, proving~\ref{item:upper}
by~\eqref{eq:round}. Allowing crossings, use all links of $H$ and an
arbitrary terminal for each clause without diagonals. This proves
$W(P)\le\base+\eta$.

\smallskip
\noindent\emph{From a tree to an assignment.}
Identify the two points of each site whether or not their edge is
present in $T$. Delete loops and choose a spanning tree $S$ of the
resulting multigraph, retaining the correspondence to the original
segments. Thus $\wgt_0(S)\le\wgt_0(T)$ and the chosen segments do not
cross.

We root $S$ at an arbitrary site. We distinguish the parent edge of each $q_j$. These
$m$ edges are distinct even for adjacent clause points. Let $b$ count
the clause points whose parent is not one of their terminals.
By Claim~\ref{cl:grid} these edges have total grid weight at least
$2m+b$. If $h$ of the $M-1$ edges of $H$ are absent, exactly $h$ edges
of $S$ remain after accounting for the distinguished edges and the
$M-1-h$ included edges of $H$. Each has grid length at least $\sqrt2$
since there are no loops or parallel edges in $S$, and all unit distances
are accounted for. Hence
\begin{equation}\label{eq:lower}
 \wgt_0(T)\ge\wgt_0(S)\ge 2m+b+M-1-h+h\sqrt2=\base+\gap h+b.
\end{equation}
The same counting applies with crossings, proving $W(P)\ge\base-\eta$.

Set aside the $b$ clauses whose parents are not terminals of their own
clause. For each other clause consider the chain of its parent terminal.
If a link is missing, including the first at the variable, set the
clause aside and charge it to one missing link. Charges are distinct.
On each remaining chain the terminal edge is of type $\mathsf{A}$, so
(\ref{rule:chain}) forces $\mathsf{A}$-edges all the way back. Request the
corresponding variable to satisfy that literal.

On an unbroken variable chain, (\ref{rule:attach}) forces a $\mathsf{B}$-edge
just after a positive request and an $\mathsf{A}$-edge just before a negative
one. Upper sites precede lower ones, so requests of both signs would
contradict~(\ref{rule:chain}). Satisfy all requests on each such chain.
For a broken variable chain, satisfy at least half of its at most three
requests, charging at most one loss to a missing variable link. Variable
links and clause links are disjoint. Thus at most $b+h$ clauses are
lost or set aside. Complete the assignment arbitrarily. For the resulting
number $u$ of unsatisfied clauses, \eqref{eq:lower} gives
\[
 \wgt(T)+\eta\ge\base+\gap h+b\ge\base+\gap(h+b)\ge\base+\gap u.
\]
This proves~\ref{item:lower}. Applying both constructions to optima
gives~\eqref{eq:two}. Each construction takes polynomial time.
\end{proof}

\subsection{The Approximation Gap}\label{sec:repeat}

If $\Phi$ is satisfiable then $\OPT(P)\le\base+\eta$, and otherwise
$\OPT(P)\ge\base+\gap-\eta$. For $\eta=10^{-3}$, since $\base\le2n$,
a $(1+1/(6n))$-approximation already distinguishes these cases with
bounds $\base+0.34$ and $\base+0.41$.

\begin{proof}[Proof of Theorem~\ref{thm:hard}]
Fix $\gamma>0$ and an integer $d\ge1$ with $d\gamma\ge1$. Let
$n_0=2M_0+m$ be the size of one copy before perturbation, with
baseline $\base=M_0-1+2m$. Put
$s=n_0+200$ and $r=2(100s)^d$. Make $r$ disjoint copies with distinct
variables, placed side by side with a gap of $101$ between consecutive
variable drawings. A chain on $y=10$ across each gap adds $100$ internal
sites. Incidence columns lie at least $100$ units inside the extreme ends,
so no unintended unit distances occur.

The horizontal span of each copy is a multiple of $100$. Translation to
the next copy is odd, reversing clause colors by parity. Since $r$ is
even and every site contributes both colors, the instance is balanced.
If $N$ is its size and $L_r$ the combined baseline, then
\[
 r\le N=rn_0+200(r-1)\le rs,\qquad L_r\le2N.
\]
The minimum unsatisfied count is $rU(\Phi)$. Apply
Lemma~\ref{lem:geometry} once with $\eta=10^{-3}$ to the combined drawing.
Since $N^{-\gamma}\le r^{-\gamma}\le1/(100s)$, a satisfiable instance
would yield a tree of weight at most
\[
 (1+N^{-\gamma})(L_r+\eta)
 \le L_r+\eta+3rs/(100s)<L_r+0.04r.
\]
An unsatisfiable instance requires at least $L_r+\gap r-\eta>L_r+0.41r$.
For fixed $\gamma$ the construction is polynomial. After integer scaling
divide lengths by the common factor, computing each to absolute error
$1/(100N)$ by rational bisection. Comparison with $L_r+0.2r$ decides
satisfiability.
\end{proof}

An FPTAS with $\eps=1/n$ would contradict Theorem~\ref{thm:hard} for
$\gamma=1$, unless $\classP=\classNP$.
%
Subtracting $W(P)$ preserves the optimal trees and changes the
approximation problem. By~\eqref{eq:two},
$\big|\OPT(P)-W(P)-\gap U(\Phi)\big|\le2\eta$.

\begin{corollary}\label{cor:extra}
Unless $\classP=\classNP$, no polynomial-time algorithm on rational
inputs in general position always returns a planar bichromatic spanning
tree $T$ with $\wgt(T)-W(P)\le2^n\big(\OPT(P)-W(P)\big)$.
\end{corollary}
\begin{proof}
Choose $\eta=2^{-n-10}$ after fixing the number of points. In the
satisfiable case the guarantee gives
$\wgt(T)\le\base+\eta+2^{n+1}\eta<\base+0.01$. Otherwise
$\wgt(T)>\base+0.41$. Compare with $\base+0.2$ as above without
computing $W(P)$. Coordinates have polynomial bit length.
\end{proof}

\begin{remark}
For total weight, each connecting chain between copies adds $101$ unit
edges, so $L_r=r\base+101(r-1)$. One unsatisfied clause per copy
increases the baseline by a fraction $r\gap/L_r\le\gap/\base$.
In fact the entire family admits a PTAS, as shown in
Appendix~\ref{sec:scheme}.
\end{remark}

\section{An Exact Algorithm for a Small Color Class}\label{sec:exact}

Borgelt et al.~\cite[Theorem~5]{borgelt} showed that a minimum-weight
planar bichromatic spanning tree can be computed in $n^{O(k^5)}$ time,
where $k=\min\{|R|,|B|\}$. Thus the problem is polynomial-time solvable
for every fixed $k$. In their concluding remarks
they asked whether one can solve it more efficiently when one color
class has constant size. We address this
question by reducing the exponent of $n$ from $O(k^5)$ to
$O(\sqrt{k})$.

\begin{theorem}\label{thm:exact}
A minimum-weight planar bichromatic spanning tree of $P$ can
be computed in $n^{O(\sqrt{k})}$ time, where $k=\min\{|R|,|B|\}$. 
\end{theorem}

Suppose that $|R|=k$. Borgelt et al.~\cite{borgelt}
enumerate the possible \emph{skeleton trees} obtained by deleting the
blue leaves of an optimal tree. For each skeleton they use an arrangement
of lines to determine how to attach the remaining blue points.

Our algorithm uses a decomposition of a triangulation containing
an optimal tree. A \emph{vertex cover} is a set containing at least one
endpoint of every edge. Since $R$ is a vertex cover of the complete
bipartite graph on $R$ and $B$, every blue point has a red neighbor
in the tree and hence in the triangulation. This bounds the branchwidth\footnote{The branchwidth of $G$ is the minimum, over all subcubic
trees with leaf set $E(G)$, of the maximum number of vertices
incident to edges on both sides of a tree edge.}
of the triangulation and, in turn, the number of boundary edges needed
to describe each subproblem.

We prove a more general result that we will use in
Section~\ref{sec:short}. The allowed edges need not be bichromatic.
For a forest $F$ we write $p(F)=\sum_{e\in E(F)}p(e)$.

\begin{lemma}\label{lem:forest}
Let $G=(P,E)$ be a straight-line graph on $n$ points in general
position with real edge weights and a vertex cover of size at
most $q$. In $n^{O(\sqrt{q+1})}$ time, we can find a maximum-weight
planar forest $(P,F)$ with $F\subseteq E$, optionally with a
specified number of edges, or report that none exists.
\end{lemma}

\paragraph{Decomposing an optimal forest.}
A \emph{branch decomposition} of a graph is a subcubic tree whose leaves
are in one-to-one correspondence with the edges of the graph. Therefore, deleting
an edge of the tree partitions the graph edges into two sets. The
\emph{middle set} consists of the vertices incident to edges in both
sets. The width of the decomposition is the maximum size of a middle
set. The \emph{branchwidth} of the graph is the minimum width of a
branch decomposition.

\begin{proof}[Proof of Lemma~\ref{lem:forest}]

Fix an optimal forest $F$ with a prescribed feasible number of edges.
We handle the empty forest separately. Add three artificial vertices
in general position with $P$ so that their triangle $\Delta$ strictly
contains $P$. Complete $F$ on its nonisolated vertices, together with
the three artificial vertices, to a straight-line triangulation
$\mathcal T$ of $\Delta$. We omit the isolated vertices of $F$ from
$\mathcal T$.

Intersect a vertex cover of $(P,E)$ of size at most $q$ with the
nonisolated vertices of $F$ and add the three artificial vertices.
The resulting set dominates $\mathcal T$. Indeed, every vertex outside
the set has an incident edge of $F$ whose other endpoint belongs to
the set. By Fomin and Thilikos~\cite[Theorems~3.22 and~2.3]{fomin},
a plane graph with a dominating set of size $s$ has branchwidth at
most $3\sqrt{4.5s}$, and $\mathcal T$ and its dual have the same
branchwidth. The hypothesis for duality holds since deleting all edges
except the sides of $\Delta$ and contracting one side gives two
parallel edges as a minor.

Take a branch decomposition of the dual of width
$w\le 3\sqrt{4.5(q+3)}$. We convert it into a hierarchy whose leaves
represent faces of $\mathcal T$. Assign each dual vertex to one of its
incident edges. Replace each leaf by the vertices assigned to its edge,
using a fork for two vertices. Prune to the minimal subtree spanning
the resulting leaves and suppress vertices of degree two.

Consider a cut inherited from the branch decomposition and a dual
edge $uv$ whose endpoints are assigned to opposite sides of the cut.
The edge $uv$ itself lies on one side. Its endpoint assigned to the
other side belongs to the middle set. Since the dual has maximum degree
three, counting multiplicities, at most $3w$ dual edges cross the cut.
A new cut separating a single dual vertex has at most three such edges.
Suppressing vertices of degree two introduces no new partition of the
remaining leaves.

Remove the leaf representing the outer face and root the tree at its
former neighbor. Each node now represents the union of the closed
triangles at the leaves of its subtree. The root represents $\Delta$.
The boundary edges of each region are precisely the primal edges dual
to the edges of the corresponding cut, with the outer face counted
on the other side. Hence every region has at most
\[
 b=\max\bigl\{3,\,3\bigl\lceil 3\sqrt{4.5(q+3)}\bigr\rceil\bigr\}
\]
boundary edges. A region may be disconnected, have holes, or consist
of pieces that meet only at vertices.


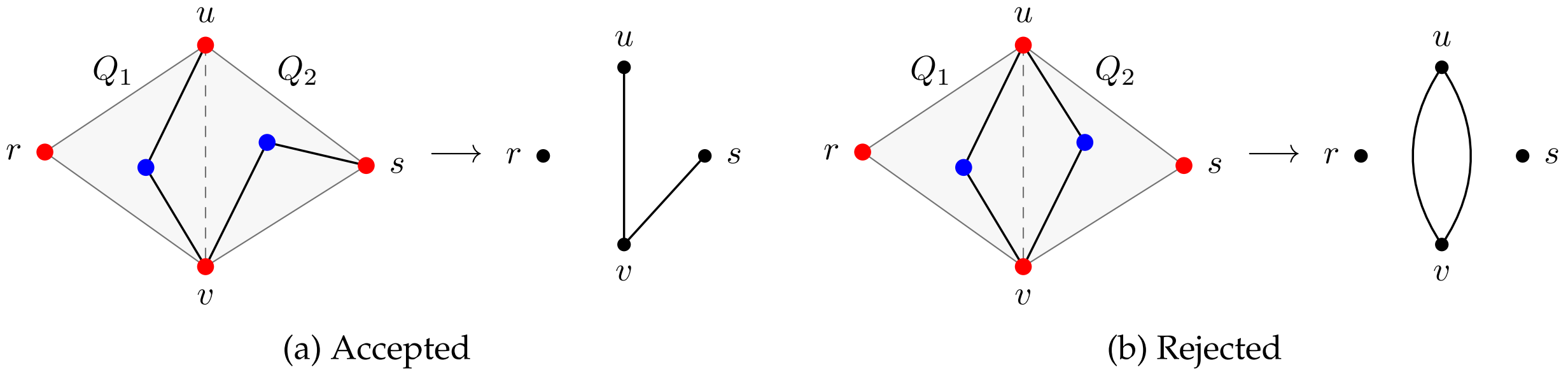
\begin{figure}[htbp]
\centering
\begin{tikzpicture}[
  font=\small,line width=.65pt,line cap=round,line join=round,
  pt/.style={circle,fill=#1,inner sep=0pt,minimum size=5pt},
  boundary/.style={black!55,thin},
  vertex/.style={pt=black,minimum size=4pt}]

\foreach \i in {0,1}{
  \begin{scope}[xshift=\i*8.50cm]
    \coordinate (u) at (0,1.15);
    \coordinate (v) at (0,-1.15);
    \coordinate (r) at (-1.67,.04);
    \coordinate (s) at (1.67,-.10);
    \coordinate (x) at (-.62,-.12);
    \coordinate (y) at (.64,.14);

    \draw[boundary,fill=black!3] (r)--(u)--(s)--(v)--cycle;
    \draw[boundary,dashed] (u)--(v);
    \node at (-.96,.88) {$Q_1$};
    \node at ( .96,.88) {$Q_2$};

    \draw (u)--(x)--(v)--(y);
    \ifnum\i=0
      \draw (y)--(s);
    \else
      \draw (y)--(u);
    \fi

    \foreach \p/\pos in {u/above,v/below,r/left,s/right}
      \node[pt=red,label=\pos:$\p$] at (\p) {};
    \foreach \p in {x,y} \node[pt=blue] at (\p) {};

    \node at (2.60,0) {$\longrightarrow$};

    \begin{scope}[xshift=4.35cm]
      \coordinate (u) at (0,.92);
      \coordinate (v) at (0,-.92);
      \coordinate (r) at (-.84,0);
      \coordinate (s) at (.84,0);
      \ifnum\i=0
        \draw (u)--(v)--(s);
      \else
        \draw (u) to[bend right=34] (v) to[bend right=34] (u);
      \fi
      \foreach \p/\pos in {u/above,v/below,r/left,s/right}
        \node[vertex,label=\pos:$\p$] at (\p) {};
    \end{scope}

    \node at (1.78,-2.03)
      {\ifnum\i=0 (a) Accepted\else (b) Rejected\fi};
  \end{scope}
}
\end{tikzpicture}
\caption{Combining forests across the dashed boundary $uv$.
(a) The abstract edges $uv$ and $vs$ form a forest.
(b) Both child forests connect $u$ to $v$, so the two copies
of $uv$ form a cycle.}
\label{fig:combine}
\end{figure}

\paragraph{Enumerating regions and combining forests.}
We now describe the algorithm, which has no knowledge of $F$,
$\mathcal T$, or the hierarchy. Enumerate all sets of at most $b$
distinct pairwise noncrossing segments with endpoints among the input
and artificial vertices. Require even degree at each boundary vertex.
Leave the unbounded cell empty and fill a cell if a generic ray from
its interior to infinity crosses an odd number of segments. Take the
union of the closures of the filled cells. Even degree makes the
parity independent of the ray. This procedure recovers every region
in the hierarchy, since crossing any boundary edge switches membership.
Keep the nonempty regions contained in $\Delta$ with exactly the
specified boundary. There are $n^{O(b)}$ possibilities.

We process the regions in increasing order of area. For each region $Q$,
store the maximum profit $A(Q,\pi,j)$ of a forest constructed as below
with $j$ edges and connectivity partition $\pi$ of the boundary vertices.
Two boundary vertices belong to the same block if and only if they
are connected in the forest. An unused boundary vertex forms a singleton
block. All edges must lie in the closed region $Q$. An impossible entry
has value $-\infty$.

For a triangular region, try every subset of its sides that belongs
to $E$ and forms a forest. The triangle may contain unused input points.
For every region $Q$, including a triangle, also try all pairs of
nonempty regions $Q_1,Q_2$ with disjoint interiors and
$Q_1\cup Q_2=Q$. Both have smaller area than $Q$. Require their
boundaries to meet only in complete common edges and common vertices.
These conditions can be tested in polynomial time by overlaying the
boundaries. They hold for every pair of children in the hierarchy.
General position excludes a vertex in the relative interior of a
boundary edge.

To combine two entries, replace each block of each child partition
by an arbitrary abstract tree on the vertices of the block. Identify
common boundary vertices and retain parallel edges. Accept the pair
if and only if the resulting multigraph is acyclic. Restrict its
connectivity partition to the boundary of $Q$ and add the edge counts
and profits of the two entries. Retain the maximum profit for each
resulting entry.
Accept the pair if and only if the resulting multigraph is
acyclic (see Figure~\ref{fig:combine}). Restrict its connectivity
partition to the boundary of $Q$ and add the edge counts and
weights of the two entries. Retain the maximum weight for each
resulting entry.

To see why this test suffices, observe that the child forests can
interact only at shared boundary vertices or along a common edge.
Their edges cannot cross properly. In a child component with $a>0$
boundary vertices, replacing the component by a tree on these $a$
vertices preserves connectivity among shared vertices and decreases
the numbers of edges and vertices by the same amount. A component
with no boundary vertex can be discarded for this test. Thus the
cycle rank of the union, counting edge copies, is unchanged. In
particular, selecting a common edge twice creates a cycle and is
rejected. Every parent boundary vertex occurs on a child boundary,
and a component that loses contact with the boundary can never
interact with a later choice.

Every accepted construction therefore gives a planar forest.
Conversely, assign each edge of $F$ to exactly one incident bounded
triangle of $\mathcal T$. The hierarchy realizes these leaf choices,
and every intermediate union is acyclic. Thus the root entry for the
prescribed number of edges attains the optimum whenever a solution
exists. Maximizing over the edge counts gives the unrestricted optimum.

There are at most $2b$ boundary vertices per region, at most $(2b)^{2b}$
partitions, and at most $n$ edge counts. Enumerating the regions and
combining entries takes $n^{O(b)}=n^{O(\sqrt{q+1})}$ time. Backtracking
recovers the forest. Rational profits require only polynomial bit
length. For exact sums of Euclidean lengths we count real RAM
operations.
\end{proof}

\begin{proof}[Proof of Theorem~\ref{thm:exact}]
Take all bichromatic edges, set $p(e)=-|e|$, and prescribe $n-1$
edges. The smaller color class is a vertex cover of size $k$.
Every forest on $P$ with $n-1$ edges is connected, and no allowed
edge is incident to an artificial vertex. Lemma~\ref{lem:forest}
with $q=k$ therefore gives a minimum-weight planar bichromatic
spanning tree.
\end{proof}

\begin{remark}
The algorithm uses the cover bound only to establish the existence
of the hierarchy. The same running time holds if some optimal forest
has a vertex cover of size at most $q$, even when the graph of all
allowed edges has no such cover. For example, the endpoints of a
maximal matching of size at most $q$ in an optimal forest give a cover
of that forest of size at most $2q$.
\end{remark}

\section{An Approximation Scheme Using Short Edges}\label{sec:short}

We now apply Lemma~\ref{lem:forest} to a class of point sets in
which both color classes may be large. The idea is to partition the
plane into squares, compute a planar bichromatic forest in each square,
and extend the union of these forests to a spanning tree.

For $\lambda>0$, recall that $E_\lambda$ is the set of bichromatic edges
of length at most $\lambda$, and let $G_\lambda=(P,E_\lambda)$. We call
the edges of $E_\lambda$ \emph{eligible}. We consider the following two
conditions.
\begin{enumerate}[label=\textup{(\Alph*)},leftmargin=2.3em]
\item\label{cond:completion} \emph{Completion.}
Every inclusion-maximal planar forest $(P,F)$ with
$F\subseteq E_\lambda$ is connected.
\item\label{cond:matching} \emph{Local matching bound.}
Every closed axis-parallel square of side $3\lambda$ contains at most
$K$ pairwise vertex-disjoint eligible edges. These edges may cross.
\end{enumerate}
Condition~\ref{cond:completion} allows us to complete any planar forest
of eligible edges by adding one eligible edge at a time. We use
condition~\ref{cond:matching} to find a small vertex cover in each cell.
For fixed $K$, the following theorem gives a PTAS.

\begin{theorem}\label{thm:short}
Let $P$ be a set of $n$ red and blue points satisfying
\ref{cond:completion} and~\ref{cond:matching} for some $\lambda>0$
and $K\ge 1$. For any $0<\eps\le 1$, one can deterministically compute
in $n^{O(\sqrt{K}/\eps)}$ time a planar bichromatic spanning tree of $P$
of weight at most $(1+\eps)\OPT(P)$. Neither $\lambda$ nor $K$ need
be given.
\end{theorem}

\subsection{Computing Forests in a Shifted Grid}

\begin{proof}[Proof of Theorem~\ref{thm:short}]
We consider the distinct bichromatic distances in increasing order
as candidate values of $\lambda$. We discard a candidate if
$G_\lambda$ is disconnected.
For each remaining $\lambda$, we give every
bichromatic edge $e$ the weight
$p(e)=\lambda-|e|$. For an eligible edge, this is the saving obtained
by using $e$ in place of an edge of length $\lambda$. Thus, for any
bichromatic spanning tree $T$, we have
\begin{equation}\label{eq:savings}
  \wgt(T)=(n-1)\lambda-p(T).
\end{equation}

Let $m=\lceil 4/\eps\rceil$ and $L=m\lambda$. Consider a grid of
axis-parallel squares of side $L$ with no point of $P$ on a grid line.
In each nonempty cell, we compute a planar forest of eligible edges
maximizing the total saving. The union $F$ of these forests is planar,
since each edge lies in the interior of its cell.

We choose a shift of the grid maximizing $p(F)$ and then add eligible
edges to $F$ while preserving planarity and acyclicity until no further
edge can be added. If the resulting forest is connected, we return it.
Otherwise, we proceed to the next value of $\lambda$.

To see that the algorithm terminates, let $\lambda_0$ be a threshold
satisfying both conditions. The length of the longest edge of
$E_{\lambda_0}$ is one of the values we consider and yields the same
set of eligible edges. By~\ref{cond:completion}, any maximal planar
forest at this threshold is a spanning tree. Thus the algorithm returns
a tree for some $\lambda\le\lambda_0$.

\paragraph{Approximation ratio.}
Let $T$ be the tree returned at threshold $\lambda$, and let $T^*$ be
an optimal planar bichromatic spanning tree. We need not assume that
all edges of $T^*$ are eligible at this threshold. Choose a shift
uniformly at random from $[0,L)^2$, and let $X$ be the set of eligible
edges of $T^*$ cut by grid lines (see Figure~\ref{fig:short-grid}(a)).
Removing $X$ and all edges longer than $\lambda$ from $T^*$ leaves
a feasible forest in each cell. Since the edges longer than $\lambda$ have
negative weight $p(e)$, removing them can only increase the total
saving. By the choice of $F$ and the eligibility of the edges added to it,
\[
 p(T)\ge p(F)\ge p(T^*)-\sum_{e\in X}p(e).
\]
For an eligible edge $e$ of $T^*$ with coordinate differences
$\Delta x_e$ and $\Delta y_e$, a vertical or horizontal grid line
cuts $e$ with probability at most
$(|\Delta x_e|+|\Delta y_e|)/L\le\sqrt{2}\,|e|/L$.
Since $p(e)\le\lambda$, we obtain from~\eqref{eq:savings} that
\begin{equation}\label{eq:profitloss}
 \wgt(T)-\OPT(P)
 \le \mathbb{E}\!\left[\sum_{e\in X}p(e)\right]
 \le \frac{\sqrt{2}\lambda}{L}\sum_{e\in E(T^*)}|e|
 \le \frac{\eps}{2}\OPT(P).
\end{equation}

\paragraph{Computing a forest in each cell.}
Fix a trial threshold $\lambda\le\lambda_0$ and a grid cell $Q$.
Let $M$ be a maximal matching of eligible edges in $Q$.
Partition $Q$ into $m^2$ squares of side $\lambda$. Assign each
edge of $M$ to one such square containing its red endpoint. Since each
edge has length at most $\lambda$, all edges assigned to a square $S$
lie in the concentric square $S^+$ of side $3\lambda$
(see Figure~\ref{fig:short-grid}(b)). Since $\lambda\le\lambda_0$,
the square $S^+$ is contained in a square of side $3\lambda_0$, and
$E_\lambda\subseteq E_{\lambda_0}$. Thus, by~\ref{cond:matching},
at most $K$ edges are assigned to $S$.

\begin{figure}[htbp]
\centering
\begin{tikzpicture}[
  font=\small,line cap=round,line join=round,line width=.65pt,
  pt/.style={circle,fill=#1,inner sep=0pt,minimum size=5pt},
  grid line/.style={black!50,thin},
  cut edge/.style={gray,dashed,line width=.65pt}]

\begin{scope}
  \draw[grid line] (0,0) rectangle (7.2,3.6) (3.6,0)--(3.6,3.6);
  \node at (.42,3.2) {$Q_1$};
  \node at (6.78,3.2) {$Q_2$};

  \foreach \i/\x/\y in {1/.48/1.78,2/1.13/2.18,3/1.8/1.82,
    4/2.48/1.50,5/3.2/1.82,6/3.98/1.92,7/4.6/2.31,8/5.26/1.84,
    9/5.94/1.44,10/6.68/1.76,11/1.38/2.95,12/1.55/1.03,
    13/.81/.67,14/2.83/.72,15/4.78/3.05,16/5.77/.68,
    17/4.97/1.06,18/4.21/.81}
    \coordinate (p\i) at (\x,\y);
  \draw (p1)--(p2)--(p3)--(p4)--(p5)
        (p2)--(p11) (p3)--(p12)--(p13) (p4)--(p14)
        (p6)--(p7)--(p8)--(p9)--(p10)
        (p7)--(p15) (p8)--(p17)--(p18) (p9)--(p16);
  \draw[cut edge] (p5)--(p6);
  \foreach \i in {1,3,5,7,9,11,13,14,17}
    \node[pt=red] at (p\i) {};
  \foreach \i in {2,4,6,8,10,12,15,16,18}
    \node[pt=blue] at (p\i) {};
  \node at (3.6,-.49) {(a) Two grid cells of side $L$};
\end{scope}

\begin{scope}[xshift=9.65cm]
  \draw[grid line] (0,0) rectangle (3.6,3.6);
  \foreach \t in {1.2,2.4}
    \draw[grid line,dashed] (\t,0)--(\t,3.6) (0,\t)--(3.6,\t);
  \draw[fill=black!5] (1.2,1.2) rectangle (2.4,2.4);
  \node at (1.51,1.53) {$S$};
  \node at (3.15,3.2) {$S^+$};
  \foreach \a/\b/\c/\d in {1.49/2.06/2.29/2.88,
                            2.11/2.10/1.32/2.93,
                            2.06/1.49/2.76/.63}{
    \draw (\a,\b) node[pt=red] {} -- (\c,\d) node[pt=blue] {};
  }
  \node at (1.8,-.49) {(b) Edges assigned to $S$};
\end{scope}
\end{tikzpicture}
\caption{(a) The dashed edge of $T^*$ is cut by a grid line.
(b) Every matching edge with its red endpoint in $S$ lies in $S^+$.
The matching edges may cross.}
\label{fig:short-grid}
\end{figure}
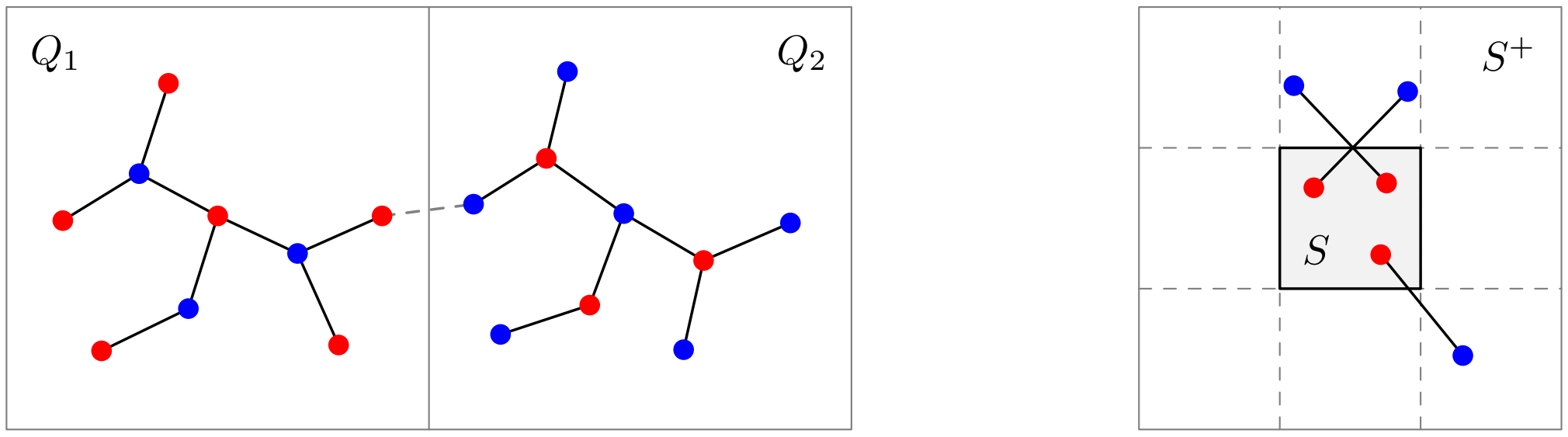

It follows that $|M|\le Km^2$. By maximality, the endpoints of $M$
form a vertex cover of size at most $2Km^2$ for the eligible edges
in $Q$. Applying Lemma~\ref{lem:forest} with these edges and weights
$p(e)$, we obtain a planar forest of maximum total saving in
$n^{O(m\sqrt{K})}=n^{O(\sqrt{K}/\eps)}$ time.

\paragraph{Choosing the shift.}
The residues of the $x$-coordinates modulo $L$ partition $[0,L)$ into
$O(n)$ intervals, and similarly for the $y$-coordinates. Within each
pair of open intervals, the assignment of points to cells is fixed.
It therefore suffices to try $O(n^2)$ shifts, one for each pair.
Since $G_\lambda$ is connected, each coordinate range is at most
$(n-1)\lambda$. After translating the coordinate minima to zero, we
can compute the residues by comparisons with $0,L,\ldots,nL$.

There are $O(n^2)$ thresholds and at most $n$ nonempty cells per shift.
Completing the forest takes polynomial time by testing for crossings
and cycles. Thus the total running time is $n^{O(\sqrt{K}/\eps)}$.
\end{proof}

\begin{remark}[Rational coordinates]
For fixed $K$ and fixed rational $\eps$, the algorithm has polynomial
bit complexity on point sets with rational coordinates. Set $\xi=\lambda/(mn)$ and use the integer
weights $\lfloor p(e)/\xi\rfloor$ when computing the forests and
choosing the shift. For $e\in E_\lambda$ and an integer $0\le j\le mn$,
testing whether this weight is at least $j$ amounts to testing
$|e|^2\le (1-j/(mn))^2\lambda^2$. As $\lambda^2$ is rational, binary search
uses only rational comparisons. Grid shifts can be computed in
$\mathbb{Q}(\lambda)$ with polynomially many bits.

Rounding loses at most $(n-1)\xi$ on the surviving edges of $T^*$.
Since $\lambda$ is the distance between two input points, the triangle
inequality gives $\lambda\le\OPT(P)$. The additional error is therefore
at most $\OPT(P)/m$, which, together with~\eqref{eq:profitloss},
gives the desired bound.
\end{remark}

\subsection{Completing a Planar Forest}

Let $U_\lambda$ be the set of eligible edges that cross no other
eligible edge.

\begin{corollary}\label{cor:short}
If $(P,U_\lambda)$ is connected and~\ref{cond:matching} holds, then
Theorem~\ref{thm:short} applies.
\end{corollary}
\begin{proof}
If a planar forest of eligible edges is disconnected, some edge of
$U_\lambda$ joins two of its components. Adding this edge creates
neither a crossing nor a cycle. Thus~\ref{cond:completion} holds.
\end{proof}

Condition~\ref{cond:completion} implies that every optimal tree
uses only eligible edges.
Otherwise, deleting all longer edges and completing the remaining
forest with eligible edges would yield a lighter tree. The following
example shows that the converse fails.

\begin{figure}[htbp]
\centering
\begin{tikzpicture}[
  font=\small,line cap=round,line join=round,line width=.65pt,
  pt/.style={circle,fill=#1,inner sep=0pt,minimum size=5pt},
  omitted/.style={black!65,dash pattern=on 2.5pt off 1.6pt}]
\foreach \i in {0,1}{
  \begin{scope}[xshift=\i*7.55cm,x=.76cm,y=.76cm]
    \coordinate (a) at (0,0);
    \coordinate (c) at (3,0);
    \coordinate (x) at (-4,5);
    \coordinate (y) at (-1,1);
    \coordinate (z) at (-2,-2);
    \draw (y)--(a)--(z);
    \ifnum\i=0
      \draw (x)--(a) (z)--(c);
      \node at (-.5,-2.76) {(a) Optimal tree $T^*$};
    \else
      \coordinate (o) at (-.75,.9375);
      \draw[omitted] (o)--(x) (o)--(a);
      \draw (y)--(c);
      \draw[black!45,thin] (-.85,.96) circle (.26cm)
        (-.61,1.20)--(.70,2.59);
      \begin{scope}[shift={(1.66,3.60)}]
        \begin{scope}
          \clip (0,0) circle (1.06cm);
          \begin{scope}[scale=4,shift={(.85,-.96)}]
            \draw[omitted] (-.75,.9375)--(-4,5) (-.75,.9375)--(0,0);
            \draw (0,0)--(-1,1)--(3,0);
            \node[pt=blue,label=left:$y$] at (-1,1) {};
          \end{scope}
        \end{scope}
        \draw[black!45,thin] (0,0) circle (1.06cm);
      \end{scope}
      \node at (-.5,-2.76) {(b) Forest $F$ of maximum total saving};
    \fi
    \node[pt=red,label=below right:$a$] at (a) {};
    \node[pt=red,label=right:$c$] at (c) {};
    \foreach \p in {x,y,z} \node[pt=blue,label={[label distance=2pt]left:$\p$}] at (\p) {};
  \end{scope}
}
\end{tikzpicture}
\caption{(a) All edges of $T^*$ have length less than $7$.
(b) The only eligible edge incident to $x$ is $ax$ (dashed),
which crosses $cy$.}
\label{fig:completion}
\end{figure}
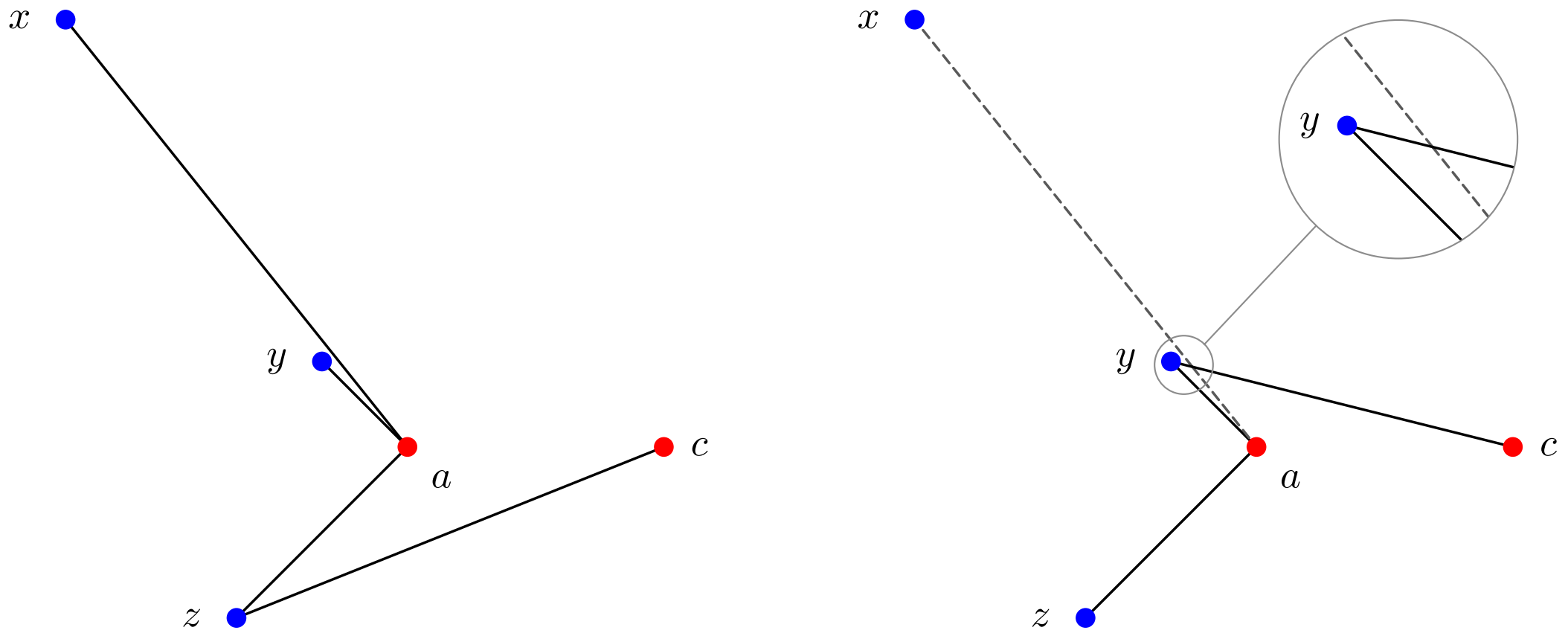

\begin{example}\label{ex:completion}
Let $\lambda=7$. Consider the red points $a=(0,0)$, $c=(3,0)$ and
the blue points $x=(-4,5)$, $y=(-1,1)$, $z=(-2,-2)$ in
Figure~\ref{fig:completion}. Only $ax$ and $cy$ cross. The squared
lengths of the bichromatic edges are
\[
\begin{array}{c|cccccc}
 e & ay & az & cy & cz & ax & cx \\ \hline
 |e|^2 & 2 & 8 & 17 & 29 & 41 & 74 .
\end{array}
\]
Without $cy$, the four remaining eligible edges form the tree $T^*$
in Figure~\ref{fig:completion}(a). Each has positive saving.
If we include $cy$, we must omit $ax$. The remaining eligible edges
form a cycle on $\{a,c,y,z\}$, with $x$ isolated. The total saving is
then maximized by taking the three shortest edges of the cycle,
giving the forest $F$ in Figure~\ref{fig:completion}(b). The lightest
planar spanning tree containing $cy$ is obtained by adding $cx$ to $F$.
We have
\[
  7<\wgt(T^*)-\wgt(F)=\sqrt{29}+\sqrt{41}-\sqrt{17}<\sqrt{74}=|cx|.
\]
The right inequality shows that $T^*$ is optimal. Since $F$ has one
fewer edge, the left inequality gives $p(F)>p(T^*)$. Thus $F$ is the
unique maximizer of $p$ among planar forests in $G_\lambda$, yet it
cannot be extended to a spanning tree in $G_\lambda$.
\end{example}

\section{An Approximation Scheme for Separated Mixed Clusters}\label{sec:clusters}

Our second PTAS uses a hierarchy of well-separated clusters. At each
of the bottom $O(1/\eps)$ levels, we solve the problem exactly within
each cluster and join the resulting trees. We return the lightest
tree obtained.

For a nonempty set $C\subseteq P$, let $D_C=\operatorname{diam}(C)$.
Fix $\delta=1/100$. We call a proper subset $C$ of $P$ a
\emph{separated mixed cluster} if it contains points of both colors and
\begin{equation}\label{eq:separation}
 D_C\le \delta\,\operatorname{dist}(C,P\setminus C),
 \qquad
 \operatorname{dist}(A,B)=\min_{a\in A,\,b\in B}|ab|.
\end{equation}
A \emph{cluster hierarchy} is a rooted tree of subsets of $P$ with root $P$.
The children of each internal node partition it into at least two
nonempty sets.

\begin{theorem}\label{thm:clusters}
Fix an integer $b\ge 2$. There is a deterministic PTAS for the
minimum-weight planar bichromatic spanning tree problem on point sets
admitting a cluster hierarchy in which
\begin{itemize}
 \item every cluster other than the root is a separated mixed cluster,
 \item each internal node has at most $b$ children, and
 \item all leaves have the same depth and each contains at most $b$ points.
\end{itemize}
The separation constant is independent of $\eps$, and the hierarchy
need not be given.
\end{theorem}

The key to the analysis is that the sum of the errors over all levels
is $O(\OPT(P))$. We bound the costs of connecting points within
clusters and joining trees across clusters separately.

\subsection{Restricting a Tree to a Cluster}

The forest induced by a cluster may have isolated vertices. We show
how to complete it to a tree.

\begin{lemma}\label{lem:restrict}
Let $T$ be a planar bichromatic spanning tree of $P$, and let
$C\subseteq P$ contain points of both colors. Suppose a disk contains
$C$ in its interior and is disjoint from $P\setminus C$. If $T[C]$ has $c_C$ components, including isolated
vertices, then we can extend $T[C]$ to a planar bichromatic spanning
tree of $C$ by adding $c_C-1$ edges. In particular,
\begin{equation}\label{eq:restrict}
 \OPT(C)\le \wgt(T[C])+(c_C-1)D_C.
\end{equation}
\end{lemma}

\begin{proof}
If $T[C]$ has no edges, apply Theorem~\ref{thm:main}. If it has no
isolated vertices, augment it to a connected planar bichromatic
graph~\cite{hurtado,hoffmann} and retain a spanning tree containing $T[C]$.

Suppose that $T[C]$ has both edges and isolated vertices. For each
isolated vertex $p$, choose an edge of $T$ incident to $p$ and let
$a_p$ be its intersection with the bounding circle
(see Figure~\ref{fig:cluster-restriction}(a)). The segments $pa_p$
are pairwise disjoint and avoid the nontrivial components of $T[C]$.
Inscribe a convex polygon in the circle with the points $a_p$ among
its vertices, adding enough vertices to enclose $C$ strictly.
A small perturbation of the auxiliary vertices along the circle
ensures general position and preserves these properties.

\begin{figure}[htbp]
\centering
\begin{tikzpicture}[
  font=\small,line cap=round,line join=round,line width=.65pt,
  pt/.style={circle,fill=#1,inner sep=0pt,minimum size=5pt},
  boundary/.style={black!50,thin}, guide/.style={black!60,dashed},
  aux/.style={circle,draw=black!65,fill=white,inner sep=0pt,minimum size=3.8pt}]
\foreach \i in {0,1}{
  \begin{scope}[xshift=\i*7.25cm]
    \coordinate (p) at (-.95,.70);
    \coordinate (q) at (1.08,-.55);
    \coordinate (u) at (-.01,.94);
    \coordinate (v) at (.45,.08);
    \coordinate (r) at (1.11,.47);
    \coordinate (s) at (-1.18,-.36);
    \coordinate (t) at (-.57,-.92);
    \coordinate (w) at (.14,-.72);
    \coordinate (ap) at (150:1.85);
    \coordinate (aq) at (330:1.85);
    \ifnum\i=0
      \draw[boundary,densely dashed] (0,0) circle (1.85cm);
      \draw[guide] (p)--(ap)--(-2.384723,1.195)
                   (q)--(aq)--(2.228723,-1.375)
                   (r)--(2.35,.98) (s)--(-2.36,-.69);
      \node at (0,-2.28) {(a) The restriction $T[C]$};
    \else
      \draw[boundary] (0:1.85) \foreach \a in {30,60,...,330}
        { -- (\a:1.85) } -- cycle;
      \draw[black!65] (ap)--(p) (aq)--(q);
      \fill[black!7] (p)--(u)--(v)--cycle;
      \draw[guide] (p)--(v);
      \draw[line width=1.15pt] (p)--(u);
      \node at (0,-2.28) {(b) Joining $p$ to $u$};
    \fi
    \draw (u)--(v)--(r) (s)--(t)--(w);
    \node[aux,label={[yshift=2pt]above left:$a_p$}] at (ap) {};
    \node[aux,label={[xshift=2pt,yshift=4pt]right:$a_q$}] at (aq) {};
    \node[pt=red,label=below:$p$] at (p) {};
    \node[pt=blue,label=above right:$q$] at (q) {};
    \node[pt=blue,label=above:$u$] at (u) {};
    \node[pt=red,label=below:$v$] at (v) {};
    \node[pt=red] at (t) {};
    \foreach \z in {r,s,w} \node[pt=blue] at (\z) {};
  \end{scope}
}
\end{tikzpicture}
\caption{(a) Deleting the dashed edges isolates $p$ and $q$.
(b) The segments $pa_p$ and $qa_q$ make $p$ and $q$ reflex corners.
The shaded triangle shows that $p$ sees $uv$.}
\label{fig:cluster-restriction}
\end{figure}
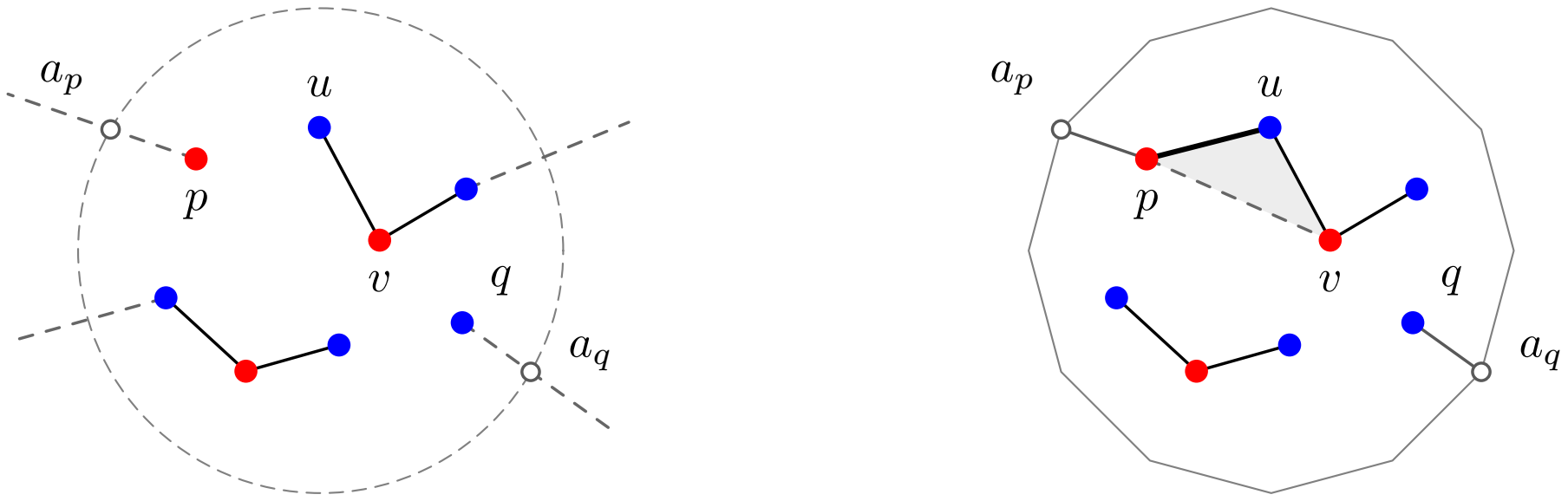

The polygon boundary and the segments $pa_p$ form a connected planar
graph with a single bounded face. Its only reflex corners are the
isolated vertices, each with angle $2\pi$. All nontrivial components
of $T[C]$ lie strictly inside this face.

We apply the visibility argument of Hoffmann and T\'oth~\cite[proof of
Lemma~6 in the author manuscript]{hoffmann}, choosing any isolated
vertex as the \emph{stem} of the face. They show that some edge $uv$
inside the face is fully visible from a corner on a shortest path
in the face from the stem to $u$ or $v$. Since such a path bends
only at reflex corners, this corner is an isolated vertex $p$.

Both $pu$ and $pv$ are unobstructed. Assume, without loss of
generality, that $u$ and $p$ have opposite colors. Add $pu$ and
delete $pa_p$ (see Figure~\ref{fig:cluster-restriction}(b)).
By visibility, $pu$ meets the nontrivial components only at $u$
and misses the remaining auxiliary segments. Thus the enlarged
component lies strictly inside the new face. Repeat until no isolated
vertex remains and apply the augmentation result. Each of the
$c_C-1$ added edges has length at most $D_C$, proving~\eqref{eq:restrict}.
\end{proof}

For a separated mixed cluster $C$, a disk of radius $2D_C$ centered
at any point of $C$ satisfies the hypothesis of Lemma~\ref{lem:restrict}.

\subsection{Joining the Trees of a Partition}

We replace each edge of a Euclidean MST of the cluster representatives
by a bichromatic edge, called a \emph{bridge}. We must choose the
endpoints so that the bridges cross neither the cluster trees nor
one another.

\begin{lemma}\label{lem:bridge}
Let $\{C_1,\ldots,C_m\}$ be a partition of $P$ into separated mixed
clusters, and let $T_i$ be a planar bichromatic spanning tree of $C_i$.
For each $i$, choose $z_i\in C_i$ and write $D_i=D_{C_i}$. Let $M$ be
a Euclidean MST of $z_1,\ldots,z_m$. In polynomial time we can join
the trees $T_i$ into a planar bichromatic spanning tree of $P$ by
adding edges of total weight at most
\begin{equation}\label{eq:bridge}
 \wgt(M)+\sum_{i=1}^m D_i\deg_M(z_i)
 \le \wgt(M)+6\sum_{i=1}^m D_i.
\end{equation}
\end{lemma}

\begin{proof}
Let $B_i$ be the closed disk of radius $D_i$ centered at $z_i$.
By~\eqref{eq:separation}, $D_i,D_j\le\delta|z_i z_j|$ for $i\ne j$.
Thus the disks are pairwise disjoint, and each $B_i$ contains $T_i$.

\paragraph{Choosing the bridges.}
Root $M$ arbitrarily and process it from the root down.
At $z_i$, let $v_0$ be the unit vector toward its parent and
$p_0\in C_i$ the endpoint of the previously chosen bridge to the
parent. At the root, set $v_0=0$.

For each child $z_j$, let $v_j$ be the unit vector from $z_i$ to $z_j$.
Choose $p_j\in C_i$ maximizing $(v_j-v_0)\cdot p_j$.
Since $p_j$ lies outside the convex hull of $C_j$, it sees an entire
edge of $T_j$~\cite[Lemma~2]{akitaya}. Let $q_j$ be the endpoint of
this edge of color opposite to $p_j$. The bridge $p_jq_j$ meets
$T_j$ only at $q_j$ (see Figure~\ref{fig:cluster-bridges}(a)).

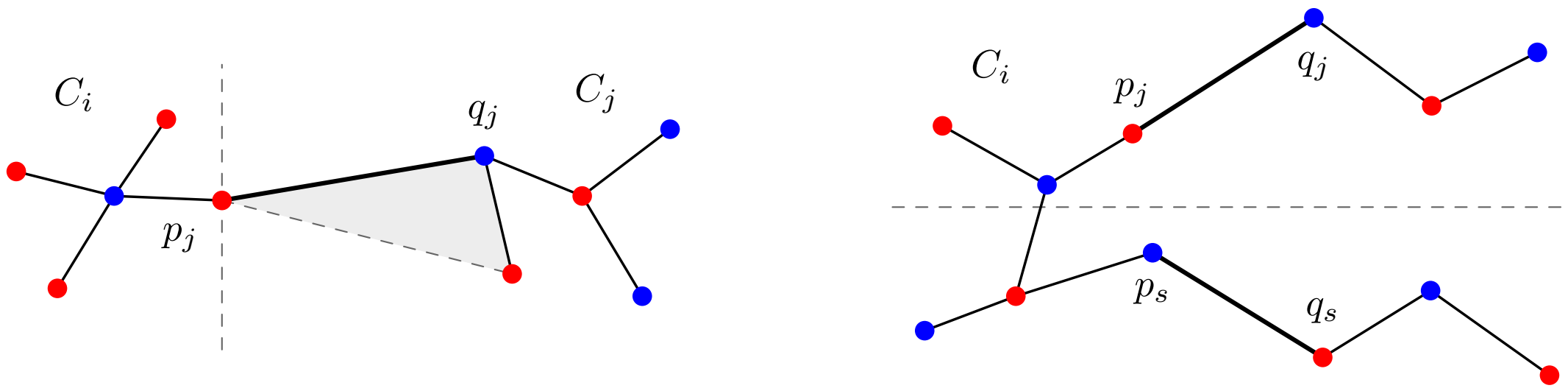
\begin{figure}[htbp]
\centering
\begin{tikzpicture}[
  font=\small,line cap=round,line join=round,line width=.65pt,
  pt/.style={circle,fill=#1,inner sep=0pt,minimum size=5pt},
  bridge/.style={line width=1.15pt},
  guide/.style={black!60,dashed,thin}]
\begin{scope}
  \coordinate (p) at (2.04,.06);
  \coordinate (q) at (4.40,.46);
  \coordinate (r) at (4.65,-.60);
  \fill[black!7] (p)--(q)--(r)--cycle;
  \draw[guide] (2.04,-1.28)--(2.04,1.28) (p)--(r);
  \draw (.19,.32)--(1.07,.10)--(.56,-.73)
        (1.07,.10)--(1.54,.79) (1.07,.10)--(p);
  \draw (r)--(q)--(5.28,.10)--(6.07,.70)
        (5.28,.10)--(5.82,-.80);
  \draw[bridge] (p)--(q);
  \foreach \x/\y in {.19/.32,.56/-.73,1.54/.79,4.65/-.60,5.28/.10}
    \node[pt=red] at (\x,\y) {};
  \foreach \x/\y in {1.07/.10,6.07/.70,5.82/-.80}
    \node[pt=blue] at (\x,\y) {};
  \node[pt=red,label=below left:$p_j$] at (p) {};
  \node[pt=blue,label=above:$q_j$] at (q) {};
  \node at (.71,1.01) {$C_i$};
  \node at (5.41,1.02) {$C_j$};
  \node at (3.14,-2.01) {(a) Choosing $p_jq_j$};
\end{scope}
\begin{scope}[xshift=8.15cm]
  \coordinate (pj) at (2.08,.66);
  \coordinate (ps) at (2.26,-.41);
  \coordinate (qj) at (3.71,1.70);
  \coordinate (qs) at (3.79,-1.35);
  \draw[guide] (-.08,0)--(6.01,0);
  \draw (.37,.73)--(1.31,.20)--(pj)
        (1.31,.20)--(1.03,-.80)--(.21,-1.11)
        (1.03,-.80)--(ps);
  \draw (qj)--(4.77,.91)--(5.72,1.39)
        (qs)--(4.76,-.75)--(5.83,-1.51);
  \draw[bridge] (pj)--(qj) (ps)--(qs);
  \foreach \x/\y in {.37/.73,1.03/-.80,4.77/.91,5.83/-1.51}
    \node[pt=red] at (\x,\y) {};
  \foreach \x/\y in {1.31/.20,.21/-1.11,5.72/1.39,4.76/-.75}
    \node[pt=blue] at (\x,\y) {};
  \node[pt=red,label=above:$p_j$] at (pj) {};
  \node[pt=blue,label=below:$p_s$] at (ps) {};
  \node[pt=blue,label={[label distance=2pt]below:$q_j$}] at (qj) {};
  \node[pt=red,label={[label distance=2pt]above:$q_s$}] at (qs) {};
  \node at (.81,1.26) {$C_i$};
  \node at (3.02,-2.01) {(b) Two bridges incident to $C_i$};
\end{scope}
\end{tikzpicture}
\caption{(a) The bridge leaves $C_i$ at a supporting line and meets
$T_j$ only at $q_j$. (b) A line perpendicular to $v_j-v_s$ separates
the bridges. Cluster diameters are exaggerated.}
\label{fig:cluster-bridges}
\end{figure}

\paragraph{Bridges incident to the same cluster.}
For each incident edge, let $w_j$ be the vector along its bridge,
directed away from $C_i$ and divided by the length of the MST edge.
As before, index $0$ denotes the parent edge, if present.

Since each endpoint moves by at most its cluster diameter, we have
$\|w_j-v_j\|\le 2\delta$. Two incident MST edges form an angle of at least $60^\circ$, since
otherwise joining their other endpoints would shorten the tree. Thus
for any two distinct incident edges,
\begin{equation}\label{eq:directions}
 (v_j-v_s)\cdot w_j\ge 1-v_j\cdot v_s-4\delta
 \ge \tfrac12-4\delta>0.
\end{equation}
The inequality also holds for $s=0$ at the root.
By the choice of $p_j$, the line through $p_j$ perpendicular to
$v_j-v_0$ supports the convex hull of $C_i$. By~\eqref{eq:directions},
$p_jq_j$ lies beyond this line except at $p_j$ and hence meets
$T_i$ only at $p_j$.

Adding the two optimality inequalities for children $z_j$ and $z_s$
gives $(v_j-v_s)\cdot(p_j-p_s)\ge0$. This also holds
for the parent $s=0$ since $p_0$ was a candidate for $p_j$.
By~\eqref{eq:directions}, the projection onto $v_j-v_s$ strictly
increases along the bridge from $p_j$ and strictly decreases along
the bridge from $p_s$. Thus the bridges can meet only at a common
endpoint (see Figure~\ref{fig:cluster-bridges}(b)).

\paragraph{Nonincident bridges.}
Let $uv$ be an edge of $M$ of length $\ell$, and let $z$ be any
third representative. Assume that $u$ and $z$ lie in the same
component of $M-uv$. Then $|zv|\ge\ell$ by the minimality of $M$. For $x=(1-t)u+tv$, $0\le t\le1$,
the triangle inequality gives $\rho=|xz|\ge |zv|-|xv|\ge t\ell$
and $|zu|\le\rho+t\ell\le2\rho$.

Write $D_u,D_v,D_z$ for the corresponding cluster diameters.
By~\eqref{eq:separation}, $D_u,D_z\le 2\delta\rho$ and
$tD_v\le\delta t\ell\le\delta\rho$. As $u$ and $v$ move within
their disks, $x$ moves by at most $(1-t)D_u+tD_v\le3\delta\rho$.
Since $5\delta<1$, the moving segment misses the disk centered at $z$.

Now move the endpoints of all MST edges simultaneously to their
bridge endpoints along straight segments. Two nonincident edges
start disjoint. At a first contact, an endpoint of one would lie on
the other, contradicting the preceding bound.

Thus the bridges and the trees $T_i$ form a planar graph. Contracting
each $T_i$ gives $M$, so this graph is a tree. The bridge replacing $z_i z_j$ has
length at most $|z_i z_j|+D_i+D_j$. Summing over the edges of $M$
and using the degree bound of six gives~\eqref{eq:bridge}.
\end{proof}

\subsection{Averaging over the Levels of the Hierarchy}

\begin{proof}[Proof of Theorem~\ref{thm:clusters}]
Let $T^*$ be an optimal planar bichromatic spanning tree of $P$.
For each cluster $C\ne P$, let $d_C$ be the number of edges of
$T^*$ leaving $C$. Each of the $c_C$ components of $T^*[C]$ is
incident to such an edge, so $1\le c_C\le d_C$.

\paragraph{The cost at one level.}
Since all leaves have the same depth, the clusters at any level
other than the root form a partition $\mathcal C$ of $P$. Let
$T_{\mathcal C}$ be the tree obtained by joining optimal trees on these
clusters by Lemma~\ref{lem:bridge}, and let $M$ be the MST used.

Let $X$ be the edges of $T^*$ between clusters. Moving their endpoints
to the representatives gives a connected multigraph, even if some
$T^*[C]$ are disconnected. Hence
\[
 \wgt(M)\le \sum_{e\in X}|e|+\sum_{C\in\mathcal C}D_Cd_C.
\]
Combining this bound with~\eqref{eq:restrict} and~\eqref{eq:bridge},
we obtain
\begin{equation}\label{eq:level}
 \wgt(T_{\mathcal C})\le \OPT(P)+
 \sum_{C\in\mathcal C} D_C(c_C-1+d_C+6)
 \le \OPT(P)+8\sum_{C\in\mathcal C}D_Cd_C.
\end{equation}

\paragraph{The total error.}
For each child $C$ of $A$, we have $D_C\le\delta D_A$
by~\eqref{eq:separation}, since $A\setminus C\ne\emptyset$.
For each $pq\in E(T^*)$, the clusters containing $p$ but not $q$
form a chain. Each has diameter at most $\delta|pq|$ by~\eqref{eq:separation}.
Since the diameters decrease geometrically, their sum is at most
$\delta|pq|/(1-\delta)$. Summing over both endpoints of every
edge of $T^*$ gives
\begin{equation}\label{eq:all-levels}
 \sum_{C\ne P}D_Cd_C\le \frac{2\delta}{1-\delta}\OPT(P).
\end{equation}
Averaging~\eqref{eq:level} over any $h$ levels other than the root
and using~\eqref{eq:all-levels}, we obtain
\begin{equation}\label{eq:level-average}
 \min_{\mathcal C}\wgt(T_{\mathcal C})
 \le \left(1+\frac{16\delta}{(1-\delta)h}\right)\OPT(P).
\end{equation}

Let $h=\lceil 1/(3\eps)\rceil$. Since $\delta=1/100$, the error
in~\eqref{eq:level-average} is at most $\eps\OPT(P)/2$.
We return the lightest tree over the bottom $h$ levels, including
the leaves. Each cluster at these levels has at most $b^h$ points.
If the hierarchy has depth less than $h$, then $|P|\le b^h$ and we
solve the entire instance exactly. In either case, each subproblem
takes constant time for fixed $b$ and $\eps$ by Theorem~\ref{thm:exact}.

\paragraph{Finding the hierarchy.}
Starting with the empty graph on $P$, insert all edges in order
of increasing length, processing ties together. Every separated mixed cluster $C$ is a component at
distance $D_C$, since it induces a clique and no edge leaves it.
The component sets form a laminar family of size $O(n)$, as each
merge reduces the number of components. Keep $P$ and the separated
mixed clusters as candidates.

For each candidate $A$, record the possible common leaf depths
of a hierarchy rooted at $A$. Depth zero is possible if and only if
$|A|\le b$. For depth $j+1$, take the inclusion-maximal proper
candidates in $A$ admitting depth $j$. They are disjoint by laminarity,
and any feasible partition into children refines this family. Thus
depth $j+1$ is possible if and only if there are at most $b$ such
candidates and they cover $A$. There are only $O(\log n)$ possible
depths, since each internal node has at least two children.
Backtracking from $P$ yields a hierarchy in polynomial time.
\end{proof}

\begin{remark}[Rational coordinates]
For rational coordinates, the scheme has polynomial bit complexity
for fixed $b$ and fixed rational $\eps>0$. Squared distances suffice
for the hierarchy and the MSTs. Visibility tests use orientations,
and projection comparisons involve at most two square roots.

Let $D$ be the larger of the two coordinate ranges of $P$. Round
lengths up to multiples of $\xi=\eps D/(2n)$ when computing the
cluster trees by enumeration and comparing the final trees.
At a level with $m$ clusters, rounding adds at most $(n-m)\xi$ to
the bound for the cluster trees and $(m-1)\xi$ to the bridge bound,
which holds for arbitrary cluster trees. Since $D\le\OPT(P)$, the
additional error is at most $(n-1)\xi\le\eps\OPT(P)/2$.
\end{remark}

\section*{Acknowledgments}
We thank Csaba D. T\'oth and Paz Carmi for helpful discussions
during the early stages of this work.

\section*{AI Disclosure}
\pdfbookmark[1]{AI Disclosure}{aidisclosure}
This work represents a human--AI collaboration between the authors
and OpenAI's ChatGPT. AI contributed substantially to the
development of the algorithmic ideas, hardness arguments, proofs,
and exposition.

\bigskip
\appendix
\section{An Approximation Scheme for the Constructed point sets}\label{sec:scheme}

Given only the colored points, we recover the underlying planar formula
and find an assignment leaving at most $U(\Phi)+\eps m/4$
clauses unsatisfied. Since $\OPT(P)\ge m$ in the original grid units,
Lemma~\ref{lem:reduction} converts this additive bound into a
multiplicative bound on the total weight, up to the perturbation error.

\subsection{Deleting a Layer of Constraints}\label{sec:layers}

We use Baker's technique~\cite{baker}. Consider a system of variables
with finite nonempty domains of size at most $q$. A constraint on
a subset of variables specifies which assignments to these variables
are allowed. Assume that each constraint involves at most $a$ variables,
where $a\ge1$, and can be tested in polynomial time. The
\emph{incidence graph} has a vertex for each variable and each constraint,
with an edge for every occurrence of a variable in a constraint.
Suppose we are given a planar embedding of this graph.

\begin{lemma}\label{lem:layers}
For every integer $h\ge2$, we can find $h$ sets of constraints
$D_0,\ldots,D_{h-1}$ such that each constraint belongs to at most
$a+1$ of the sets. For each $j$ we can find an assignment satisfying
a maximum number of constraints outside $D_j$ in time $q^{O(ah)}$
times a polynomial in $h$ and the input size.
\end{lemma}
\begin{proof}
Form layers by removing all vertices incident to the outer face,
then removing the vertices on the new outer face, and so on.
Number the layers starting at zero. For a residue $j$ modulo $h$,
delete all vertices whose layers have residue $j$. Let $D_j$ consist
of the deleted constraints and all constraints incident to a deleted
variable. Remove also the vertices of these latter constraints.
A constraint belongs to $D_j$ only if its own layer or the layer of
one of its at most $a$ variables has residue $j$.

The layer indices of adjacent vertices differ by at most one, since
removing the earlier vertex exposes each remaining neighbor to the
outer face. Thus each remaining component lies in at most $h-1$
consecutive layers. In the inherited embedding it is $(h-1)$-outerplanar.
Indeed, deleting vertices outside this component can only expose
vertices earlier, and its first occupied layer is on its outer face.
By the constructive treewidth bound for $(h-1)$-outerplanar
graphs~\cite{katsikarelis}, we can compute a tree decomposition of
width at most $3(h-1)-1$ for each component.

In each bag replace every constraint vertex by all the variables of
that constraint. The resulting bags have size $O(ah)$. Each retained
constraint has all its variables together in a bag. For each variable,
the bags containing it still induce a connected subtree, since the
original subtree for each incident constraint met the original subtree
of the variable in a bag containing the corresponding edge.

Root the decomposition and assign each retained constraint to one
bag containing all its variables. For a bag $B$ and an assignment
$\sigma$ of its variables, let $f_B(\sigma)$ count the constraints
assigned to $B$ that $\sigma$ satisfies. Compute, from the leaves up,
\[
 F_B(\sigma)=f_B(\sigma)+
   \sum_{A\text{ child of }B}
   \max_{\theta:\ \theta|_{A\cap B}=\sigma|_{A\cap B}}F_A(\theta).
\]
A variable occurring in two child subtrees must also occur in $B$.
Thus the choices in the different subtrees agree wherever necessary,
and the recurrence computes the maximum number of satisfied constraints
in the subtree subject to $\sigma$. Take a maximum at each root and
recover the assignments by backtracking. Assign deleted variables
arbitrarily. There are $q^{O(ah)}$ assignments or pairs of assignments
to consider per bag or adjacent pair of bags, proving the time bound.
\end{proof}

\subsection{Recovering the Formula and Computing the Tree}

\begin{proposition}\label{prop:scheme}
For the point sets of Lemma~\ref{lem:reduction}, in the coordinate
system of the construction before integer scaling, there is a
$(1+\eps)$-approximation algorithm for the minimum-weight planar
bichromatic spanning tree problem running in time
$2^{O(1/\eps)}$ times a polynomial in the input size. The algorithm
is given only the points and their colors.
\end{proposition}
\begin{proof}
We may assume $0<\eps\le1$. Round each point to its nearest grid
location. Locations containing two points are sites, and those
containing one point correspond to clauses. The maximal intervals
of consecutive occupied grid positions on $y=-10$ give exactly the
variable intervals. The side of the variable line on which a clause
point lies determines the sign of the clause. By Claim~\ref{cl:grid},
the sites at distance two from it are exactly its terminal sites.
Starting at each terminal site, follow unit edges back to the first
site with $y=10$ or $y=-10$. Until then there is a unique continuation,
since the internal sites of the clause chain have degree two in $H$.
This determines the corresponding variable and recovers the drawing
of the incidence graph. The positions of the turns and the names of
the two points of each site follow from the chains, grid parity, and
colors.

Apply Lemma~\ref{lem:layers} with $a=3$, $q=2$ and
$h=\lceil16/\eps\rceil$ to the recovered formula. Since each clause
belongs to at most four of the sets, some $D_j$ contains at most
$4m/h\le\eps m/4$ clauses. An assignment maximizing the number of
satisfied clauses outside this set leaves at most $U(\Phi)+\eps m/4$
clauses unsatisfied in all. This is the usual layer argument for
planar maximum satisfiability~\cite{khanna}. By Lemma~\ref{lem:reduction}
the tree constructed from the assignment has weight at most
\[
       \base+\gap\big(U(\Phi)+\eps m/4\big)+\eta
            \le \OPT(P)+\gap\eps m/4+2\eta .
\]
Since $\OPT(P)\ge\base-\eta\ge m$ and $\OPT(P)\ge n/2-1-\eta$,
the error is at most $\eps\OPT(P)$ for $n\ge10/\eps$. Indeed,
$\eps\OPT(P)\ge3$ in this case.

For $n<10/\eps$, we use the fact that an optimal tree $T^*$ has small
grid weight. By~\eqref{eq:two} and~\eqref{eq:round},
$\wgt_0(T^*)\le\base+\gap m+2\eta<3n$. Fix a root point and consider
a depth-first traversal of $T^*$. For each of its $2(n-1)$ moves,
record the two signed differences of grid coordinates and one bit
distinguishing the two possible points at the destination. Encode an
integer $z$ by its sign bit, $|z|$ ones, and a terminating zero. Each
edge is traversed twice, and the sum of its absolute coordinate
differences is at most $\sqrt2$ times its grid length. Thus the
entire record uses at most
\[
               10(n-1)+2\sqrt2\,\wgt_0(T^*)<20n
\]
bits. Decode all binary strings of length at most $20n$ from the fixed
root. Keep only valid walks whose distinct edges form a planar
bichromatic spanning tree. These include a traversal of $T^*$.
Compute each candidate's weight to absolute error $\eps/4$ by
approximating each edge length within $\eps/(4n)$. A tree of minimum
computed weight has weight at most $\OPT(P)+\eps/2\le(1+\eps)\OPT(P)$.
Both cases have the claimed running time.
\end{proof}

This also applies to the balanced integer instances of
Theorem~\ref{thm:hard}. The number of points and the fixed value
$\eta=10^{-3}$ determine the scaling factor $L^{14}$ in Lemma~\ref{lem:geometry}. Dividing by
this factor restores the original construction, including the
connecting chains between copies.

\end{document}